\pdfoutput=1
\PassOptionsToPackage{numbers,square,sort&compress}{natbib}
\PassOptionsToPackage{table,dvipsnames}{xcolor}
\documentclass[]{style/company_light} %

\usepackage[utf8]{inputenc}
\usepackage{hyperref}
\usepackage{url}
\usepackage{booktabs}
\usepackage{amsfonts}
\usepackage{amsmath}
\usepackage{nicefrac}
\usepackage{microtype}
\usepackage{graphicx}
\usepackage{float}
\usepackage{subcaption}
\usepackage{multirow}
\usepackage{enumerate}
\usepackage{enumitem}
\usepackage[most]{tcolorbox}
\usepackage{adjustbox}
\usepackage{array}
\usepackage{amssymb}
\usepackage{tabularx}
\usepackage{longtable}
\usepackage{listings}
\usepackage{needspace}

\makeatletter
\def\fps@figure{htbp}
\def\fps@table{htbp}
\makeatother

\newcommand{\compactfloatlayout}{%
  \renewcommand{\topfraction}{0.92}%
  \renewcommand{\bottomfraction}{0.88}%
  \renewcommand{\textfraction}{0.08}%
  \renewcommand{\floatpagefraction}{0.85}%
  \setcounter{topnumber}{3}%
  \setcounter{bottomnumber}{2}%
  \setcounter{totalnumber}{4}%
  \setlength{\textfloatsep}{10pt plus 2pt minus 2pt}%
  \setlength{\intextsep}{10pt plus 2pt minus 2pt}%
  \setlength{\floatsep}{8pt plus 2pt minus 2pt}%
  \interlinepenalty=0\relax
  \clubpenalty=10000\relax
  \widowpenalty=10000\relax
  \raggedbottom
}

\NewDocumentCommand{\todo}
{ mO{} }{\textcolor{magenta}{\textsuperscript{\textit{TODO}}\textsf{\textbf{\small[#1]}}}}

\title{ProgramBench Pro: Can Coding Agents Rebuild Real-World GUI Applications?}
\author[*,\dagger,1,12]{Deyao Hong}
\author[*,1,12]{Yixuan Shi}
\author[*,1,12]{Yuchun Chen}
\author[*,1,12]{Jiayi Jiang}
\author[*,1]{Chengxing Xie}
\author[12]{Wenyi Li}
\author[1,12]{Zheng Jiang}
\author[1]{Erle Zhu}
\author[1]{Junxiao Yang}
\author[1]{Bo Zhang}
\author[1]{Mingyu Su}
\author[2,12]{Mingju Gao}
\author[12]{Yizhe Chi}
\author[1,12]{Xiangyang Wang}
\author[1,12]{Youjie Zheng}
\author[5]{Kaicheng Yang}
\author[1]{Tianwei Luo}
\author[1]{Xinyu Liu}
\author[3]{Hengchang Liu}
\author[4]{Junhao Wang}
\author[5]{Yuchen Fan}
\author[1]{Bingxiang He}
\author[6]{Cheng Qian}
\author[9]{Shulin Tian}
\author[8]{Sitian Tu}
\author[10]{Haonian Ji}
\author[8]{Huichi Zhou}
\author[7]{Mengyue Yang}
\author[11]{Lingrui Mei}
\author[10]{Huaxiu Yao}
\author[1,12]{Kaisen Yang}
\author[\ddagger,12]{Calvin Xiao}
\author[\ddagger,1,12]{Huan-ang Gao}

\affiliation[1]{THU}
\affiliation[2]{PKU}
\affiliation[3]{RUC}
\affiliation[4]{CUHK}
\affiliation[5]{SJTU}
\affiliation[6]{UIUC}
\affiliation[7]{Bristol}
\affiliation[8]{UCL}
\affiliation[9]{NTU}
\affiliation[10]{UNC-Chapel~Hill}
\affiliation[11]{UCAS}
\affiliation[12]{Einsia.AI}
\contribution[*]{Equal Contribution}
\contribution[\dagger]{Project Lead}
\contribution[\ddagger]{Corresponding Authors}
\affillogo{%
  \includegraphics[height=0.72cm]{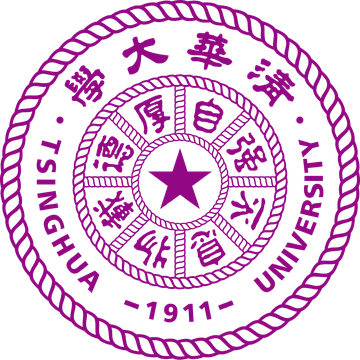}\hspace{0.42cm}%
  \includegraphics[height=0.72cm]{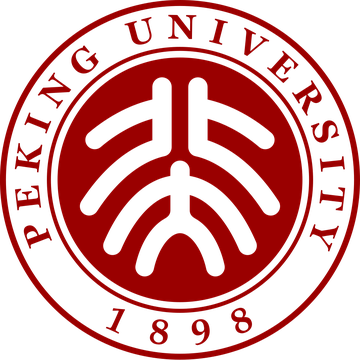}\hspace{0.42cm}%
  \includegraphics[height=0.72cm]{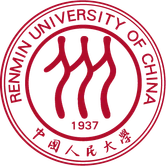}\hspace{0.42cm}%
  \includegraphics[height=0.72cm]{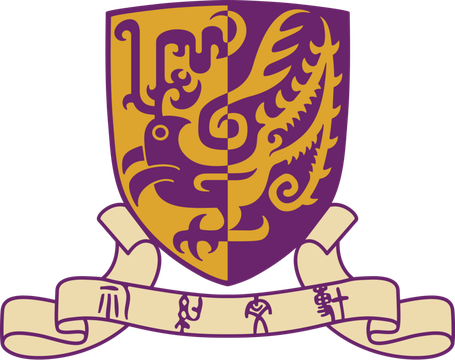}\hspace{0.42cm}%
  \includegraphics[height=0.72cm]{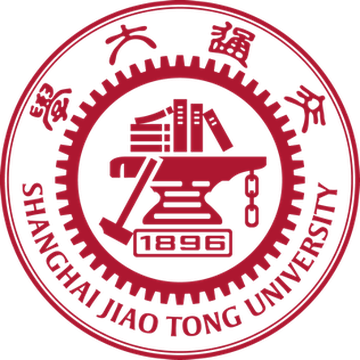}\hspace{0.42cm}%
  \includegraphics[height=0.72cm]{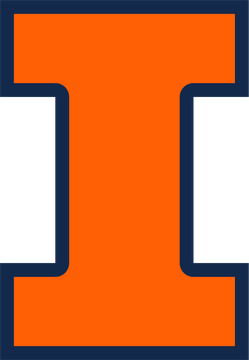}\hspace{0.42cm}%
  \includegraphics[height=0.72cm]{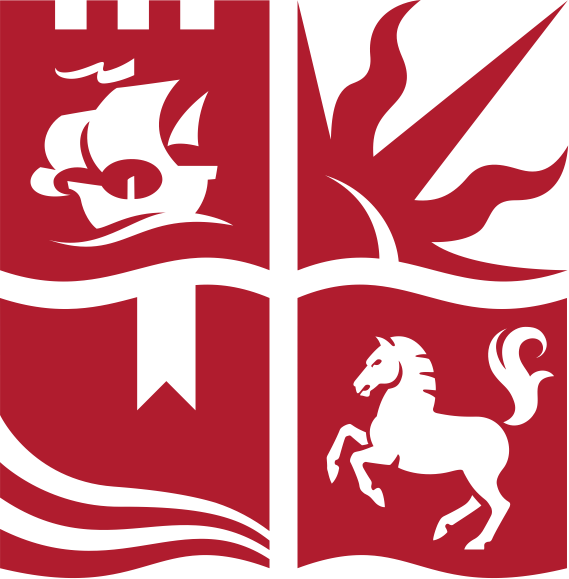}\hspace{0.42cm}%
  \raisebox{0.11cm}{\includegraphics[height=0.50cm]{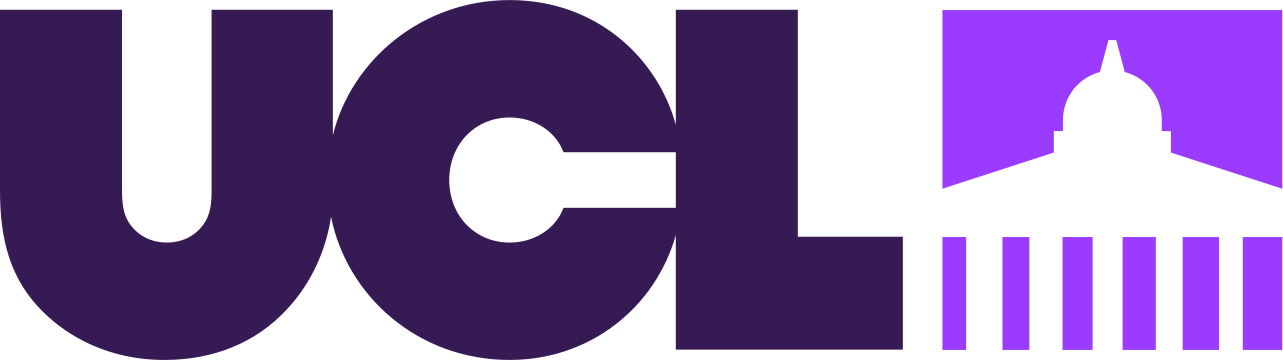}}\hspace{0.42cm}%
  \includegraphics[height=0.72cm]{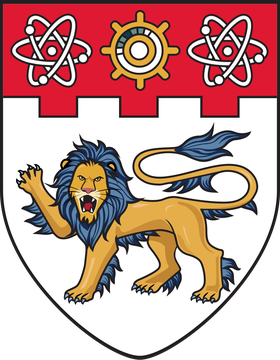}\hspace{0.42cm}%
  \includegraphics[height=0.72cm]{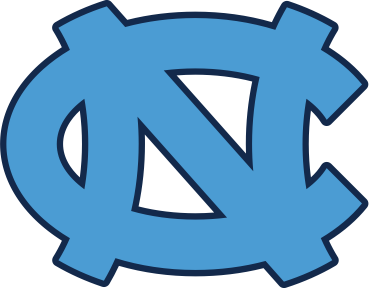}\hspace{0.42cm}%
  \includegraphics[height=0.72cm]{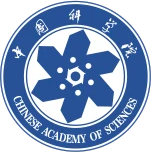}\hspace{0.42cm}%
  \includegraphics[height=0.72cm]{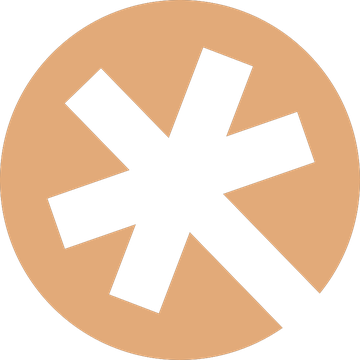}%
}

\abstract{%
Coding agents have made substantial progress in bug fixing and feature development, yet their ability to independently build complete, real-world software remains insufficiently evaluated. Existing benchmarks either rely on predefined codebases and specifications, restrict black-box reconstruction to CLI tools, or evaluate isolated UI rendering rather than complete end-to-end workflows. To close this gap, we introduce \textbf{ProgramBench Pro}, a benchmark of 37 mature applications spanning 5 categories: full-stack web, browser front-end, desktop document, desktop media, and terminal TUI. Agents explore reference software through a black-box interface and build an independent implementation within eight hours, without access to source code, feature lists, or hidden tests. Evaluation is organized into episodes, each covering one complete usage scenario: an agentic verifier judges frontend behavior, deterministic scripts check backend state, and an episode earns credit only if all of its checkpoints pass. Across 21 model–effort combinations of 11 frontier models, the best score is 69.1, and 7 models score below 35 at their best configurations, indicating that current models still fall well short of independently developing complete software. Further trajectory analysis and ablations show that models overlook complex behavioral variants, struggle to develop desktop applications that rely on visual interaction, and frequently misjudge remaining time and completion. Multi-agent orchestration that combines parallel exploration, distributed implementation, and differential verification improves behavioral coverage. Overall, ProgramBench Pro provides a unified benchmark for studying real-world application development, long-horizon planning, and reliable self-verification.
}

\date{\today}
\metadata[Homepage]{\url{https://lab.einsia.ai/programbench-pro}}
\correspondence{\email{nana@einsia.ai}}

\begin{document}

\maketitle

\compactfloatlayout
\section{Introduction}

Coding agents are progressing from function implementation to bug fixing, feature development, and sustained evolution of real-world codebases. Through tool use, execution feedback, and long-horizon planning~\citep{yao2022react,shinn2023reflexion}, agents can repeatedly modify code and run tests within development environments to tackle increasingly complex software engineering tasks~\citep{chen2021codex,jimenez2024swebench,sweevo2025}. Yet most of these tasks start from an existing codebase, where agents only need to make changes within a given architecture. This raises a natural question: \emph{Can coding agents independently design and build complete, real-world software?} This capability requires agents to infer requirements from existing software behavior, choose the system structure, and deliver an independent implementation that supports realistic usage scenarios.

Testing this capability requires evaluating the entire development loop under a limited time budget: an agent must explore a running application to infer requirements, choose its own system structure, implement interdependent features across browser, desktop, or terminal interfaces, and verify that complete usage scenarios work end to end. Reconstructing mature applications that have evolved over many years—accumulating interdependent features and fine-grained behaviors—directly tests these demands. Yet existing benchmarks isolate only parts of this process.
Repository-level tasks such as SWE-bench primarily assess modifications to existing codebases~\citep{jimenez2024swebench}, while repository generation tasks typically provide predefined scaffolds or requirement documents~\citep{zhao2025commit0,li2024devbench}. Recent black-box reconstruction benchmarks, ProgramBench and MirrorCode, require agents to reimplement a program from its executable behavior, but focus mainly on command-line programs~\citep{yang2026programbench,adamczewski2026mirrorcode}. Website generation benchmarks such as WebGen-Bench and FrontendBench, along with their successors, emphasize rendered pages and front-end interactions~\citep{lu2025webgenbench,zhu2025frontendbench,qiao2026joyfrontbench,bai2026gamedevarena}. For mature applications, however, a rendered interface does not guarantee correct backend data, and passing individual feature checks does not guarantee that an entire workflow succeeds.

\begin{figure}[t]
  \centering
  \includegraphics[width=\linewidth]{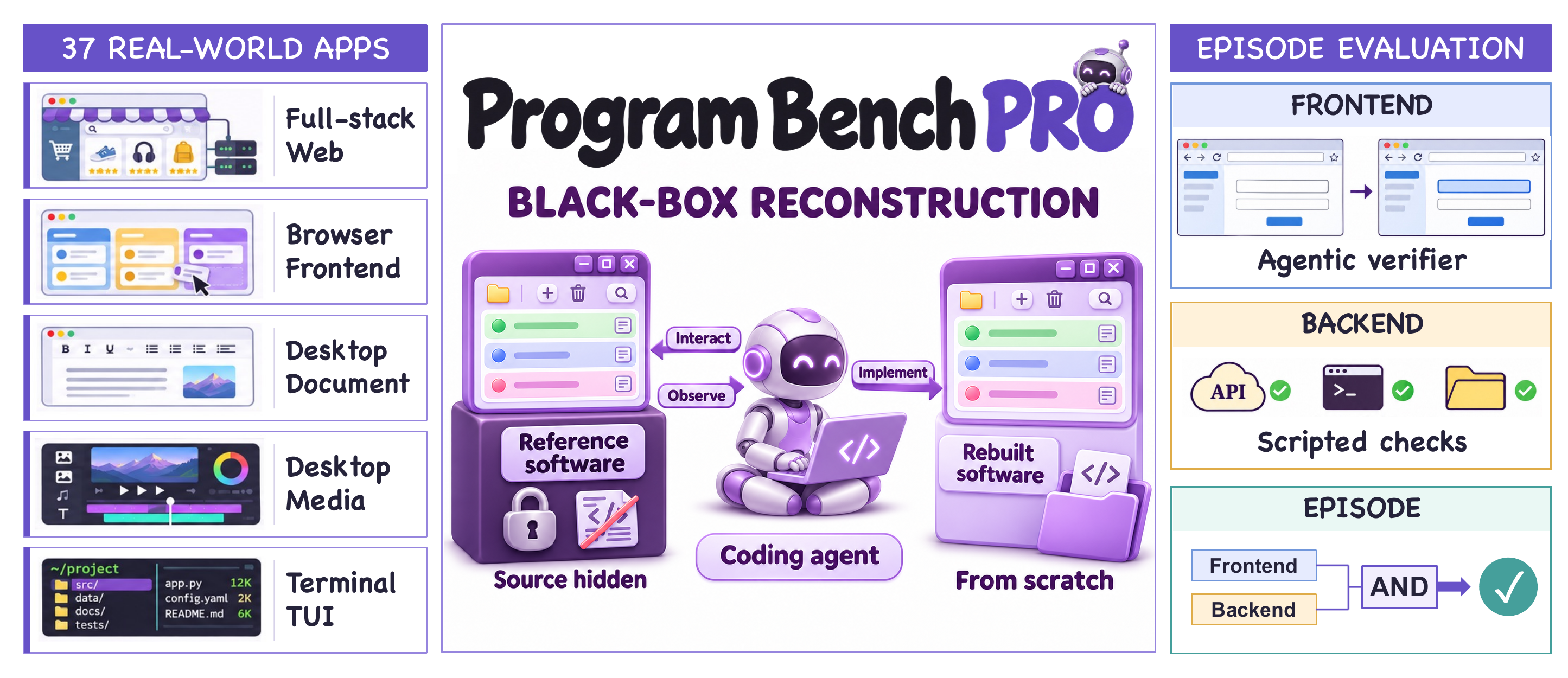}
  \caption{\textbf{Overview of ProgramBench Pro.} Left: 37 mature applications across five categories. Center: agents reconstruct reference applications through black-box exploration. Right: episodes represent complete usage scenarios, with an agentic verifier checking frontend interactions and deterministic scripts checking backend outcomes. An episode succeeds only when all its checkpoints pass.}
  \label{fig:framework}
\end{figure}

We therefore introduce \textbf{ProgramBench Pro}, a benchmark for long-horizon black-box reconstruction of real-world applications. As illustrated in Figure~\ref{fig:framework}, the benchmark comprises 37 mature open-source applications across five categories: full-stack web, browser front-end, desktop document, desktop media, and terminal TUI. Each task provides the application name, execution constraints, and an interactive reference application, without exposing source code, feature lists, or hidden tests. Starting from an empty workspace, the agent has eight hours to explore reference behavior through a black-box interface and produce an independently executable implementation. We evaluate each submission at the episode level, where an episode represents a complete usage scenario comprising a sequence of actions with associated frontend and backend checkpoints. An agentic verifier operates the candidate and compares its behavior against reference screenshots to assess frontend functional semantics, while deterministic scripts check backend outcomes across APIs, CLIs, and files; an episode succeeds only if all its checkpoints pass.

Across 21 model--effort configurations of 11 frontier models, the best configuration, Claude Sonnet 5.5 (\texttt{max}), scores only 69.1, and 7 models score below 35 at their best configurations, showing that current agents still struggle to reproduce complete applications. Performance also diverges sharply across interaction modalities: whereas terminal TUI output can be compared precisely as text (peaking at 86.6), desktop applications require interpreting visual interfaces and inferring underlying file formats and computation logic, lowering peak scores to 69.4 on desktop document and 52.6 on desktop media. Trajectory analysis and ablations further show that models often overlook complex behavioral variants, where a few critical errors break real usage. Effective multi-agent orchestration helps mitigate this: Sonnet combines parallel exploration, distributed implementation, and differential verification to cover more behavioral details, and disabling subagents lowers its overall score by 15.0 percentage points—and by 23.8 points on full-stack web, where many interface behaviors must align simultaneously. Models also frequently misjudge remaining time and completion, underestimating their remaining budget and declaring completion while substantial functionality is still missing.

Our main contributions are:

\begin{enumerate}[leftmargin=1.5em,itemsep=3pt,topsep=3pt,parsep=0pt]
  \item \textbf{A benchmark for real-world application reconstruction.} We construct 37 black-box reconstruction tasks across five categories of mature applications, jointly evaluating autonomous exploration, system building, and long-horizon development under a uniform eight-hour budget.
  \item \textbf{An evaluation protocol for complete usage scenarios.} We organize frontend and backend checkpoints into episodes, combining an agentic verifier with deterministic scripts to test end-to-end behavior.
  \item \textbf{Findings on software development capabilities.} Trajectory analysis and ablations reveal that models overlook complex behavioral variants, struggle to develop complex desktop applications requiring visual interaction, and inaccurately assess remaining time and completion. Multi-agent orchestration that combines parallel exploration, distributed implementation, and differential verification improves coverage of complex behavioral variants.
\end{enumerate}
\FloatBarrier

\section{ProgramBench Pro}
\label{sec:benchmark}

ProgramBench Pro asks a direct question: given only black-box access to a running application, can a coding agent reconstruct an independent system that behaves the same way? Below, we formalize this reconstruction task (Section~\ref{subsec:task_formulation}), describe how the $37$ benchmark tasks and their isolated environments are built (Section~\ref{subsec:composition}), and present our episode-based evaluation protocol (Section~\ref{subsec:protocol}).

\subsection{Task Formulation}
\label{subsec:task_formulation}

In each task, the agent observes a running application without access to its source code and builds an independent, behaviorally consistent implementation from scratch. Formally, a task is a four-tuple
\begin{equation}
  \tau = (R,\; O,\; I,\; E).
  \label{eq:task}
\end{equation}
Here, $R$ is the reference software: a runnable, unmodified upstream release deployed in an isolated container from a fixed initial state. $O$ is the black-box interface, which defines what operations can be issued to a running program and what observations are returned; for any program $X$, we write $o = O_X(q)$ for the observation obtained after executing operation $q$ on $X$. Because $O$ is decoupled from any particular codebase, the same interface drives both $R$ and the agent's own implementation. $I$ is a natural-language task instruction stating the software name, delivery requirements, and runtime constraints, without listing features or revealing any test details. Finally, $E$ is a hidden episode set used for evaluation: each episode starts from a clean initial state, drives the program under test through one usage scenario via $O$, and compares its observations at designated checkpoints against results pre-recorded from $R$ in the same scenario (Section~\ref{subsec:protocol}).

At run time, the agent receives the instruction $I$ together with the interface $O$, which supports, among others, GUI operations, API and CLI calls, restricted file reads and writes, and state resets. After reading $I$, an agent $\mathcal{A}$ interacts with $R$ solely through $O$, issuing an operation $q_t$ at step $t$ and receiving $o_t = O_R(q_t)$. Within a wall-clock time budget $T$ ($8$ hours), it delivers an implementation consisting of source code and a startup script:
\begin{equation}
  P = \mathcal{A}^{O_R}(I;\, T),
  \label{eq:agent_output}
\end{equation}
where the superscript $O_R$ indicates that every access to $R$ passes through $O$. Throughout the run, the agent has no internet access and sees neither the source code of $R$ nor the episode set $E$.

Ideally, $P$ should achieve \emph{observational equivalence} with $R$ under $O$:
\begin{equation}
  \mathrm{obs}_O(P, u) \;\simeq\; \mathrm{obs}_O(R, u), \qquad \forall\, u \in \mathcal{U},
  \label{eq:obs_equiv}
\end{equation}
where $\mathcal{U}$ is the set of all usage scenarios of the software, $\mathrm{obs}_O(X, u)$ is the observation sequence obtained by executing scenario $u$ on program $X$, and $\simeq$ is an equivalence that permits implementation-specific differences. Since $\mathcal{U}$ cannot be enumerated, evaluation approximates~\eqref{eq:obs_equiv} with a hidden episode set $E \subset \mathcal{U}$, and the task score is the fraction of episodes that $P$ passes (Section~\ref{subsec:protocol}).

\subsection{Benchmark Construction and Composition}
\label{subsec:composition}

\paragraph{Where the tasks come from.} Every reference target is drawn from widely used, mature open-source software on GitHub and broader open-source communities, shipped as an unmodified official upstream release that runs standalone offline. These projects carry broad real-world adoption and long-evolved feature sets, averaging roughly $18{,}000$ stars (reaching up to $84{,}000$ stars), with most having over $10$ years of development history. Representative applications across domains include Gitea, Joplin, Zotero, Audacity, MuseScore Studio, and lazygit.

\paragraph{Five categories across interaction surfaces and stacks.} The $37$ tasks fall into five categories by application form; per-category statistics and the full task list are given in Appendix~\ref{app:task_catalog}. {\bfseries Full-stack web} ($7$ tasks) covers self-hosted systems with backend services, persistent storage, browser interfaces, and network APIs, focusing on frontend--backend coordination and server-side state management. {\bfseries Browser front-end} ($7$ tasks) consists of client-side interactive tools and editors running entirely inside the browser, involving rich page interactions, local storage, clipboard operations, and file import/export. {\bfseries Desktop document} ($8$ tasks) targets native desktop software for note-taking, spreadsheets, reference management, and document annotation, combining graphical interface operations with multi-format document I/O and command-line utilities. {\bfseries Desktop media} ($7$ tasks) spans native multimedia suites for audio editing, image processing, music notation, and sequencing, pairing complex graphical workspaces with media file processing and rendering conversions. {\bfseries Terminal TUI} ($8$ tasks) features keyboard-driven terminal programs that commonly work alongside command-line arguments, configuration files, and workspace files.

\paragraph{How cheating is prevented.} We restrict opportunities to bypass the reconstruction task through network isolation, black-box access, and hidden tests. First, the solving container is disconnected from external networks throughout development, preventing the agent from obtaining reference source code or existing implementations from external sources. Second, the reference software and the agent execute in separate containers that share neither a filesystem nor a process space. The reference container also remains offline, and the agent image excludes the reference source code, binaries, and installation packages. The agent can explore reference behavior only through the black-box interface and can use the same runtime locally to launch and self-test its own implementation. Features of the reference software that can execute arbitrary commands or access arbitrary paths, such as plugin scripts and external program invocations, are also disabled to prevent the agent from bypassing this boundary. Finally, hidden episode definitions, scoring code, and reference data are not exposed to the solving environment. Evaluation is conducted separately after submission to prevent agents from hard-coding behavior for known tests or tampering with scoring.

Appendix~\ref{app:task_construction} details the task and episode construction process: for each task, four seed episodes are first constructed under human supervision, after which an agent extends functional coverage, followed by human spot checks and a full evaluation of the original software for acceptance.

\subsection{Evaluation Protocol}
\label{subsec:protocol}

\paragraph{Why evaluate at the episode level?} Our unit of evaluation is the \emph{episode}: one complete usage scenario of the software, consisting of a sequence of operations and several checkpoints. Every episode starts from a fresh program instance and a clean initial state, and passes only if all of its checkpoints pass. This design has two motivations. First, software capabilities show up in multi-step interactions and state changes, so only scenario-level evaluation can test whether a complete functional chain works; WebArena, WorkArena, and AndroidWorld likewise evaluate on realistic workflows~\citep{zhou2023webarena,drouin2024workarena,rawles2024androidworld}. Second, a single failed checkpoint may mean that a core feature is unusable, so the overall checkpoint pass rate does not accurately reflect how much functionality actually works~\citep{yang2026programbench}; grouping checkpoints by scenario confines each failure to its own scenario, and all scenarios carry equal weight in aggregation.

\paragraph{Frontend and backend checkpoints.} The checkpoints in an episode fall into two types, which check visible on-screen behavior and underlying state respectively; both are compared against results pre-recorded from the reference software in the same scenario. {\bfseries Frontend checkpoints} are judged by an \emph{agentic verifier} and cover visible interactions in GUIs and terminals: given the functional goal, inputs, and acceptance criteria, the verifier operates the software under test through the black-box interface and compares the screens before and after each operation with those recorded from the reference software, judging whether the functional behavior is consistent without requiring pixel-identical appearance. {\bfseries Backend checkpoints} are judged by deterministic scripts, which retrieve results via APIs, CLIs, the clipboard, or files, normalize them, and compare them item by item against the recorded reference results.

\Needspace{6\baselineskip}
\paragraph{Scoring.} Let $E_i$ be the hidden episode set for task $i \in \{1, \dots, 37\}$ and $P_i$ the agent's submitted implementation. The task score $S_i$ is the proportion of episodes passed, and a model's overall benchmark score $S$ is the mean across all $37$ tasks:
\begin{equation}
  S_i = \frac{1}{|E_i|} \sum_{e \in E_i} \mathbf{1}\bigl[P_i \text{ passes all checkpoints in } e\bigr],
  \qquad
  S = \frac{1}{37} \sum_{i=1}^{37} S_i.
  \label{eq:score}
\end{equation}

\section{Experiments}
\label{sec:experiments}

\subsection{Experimental Setup}
\label{subsec:setup}

We evaluate $21$ model--effort configurations of $11$ frontier models (listed in Table~\ref{tab:main-results}) on all $37$ tasks, yielding $777$ task-level evaluations. GPT-family models use Codex as the agent harness and all other models use Claude Code, and frontend checkpoints are judged by \texttt{kimi-k3} as the agentic verifier. We report the episode pass rate defined in Section~\ref{subsec:protocol} as a percentage, along with the mean task score within each application category. Container resources, network restrictions, and the remaining runtime settings are given in Appendix~\ref{app:evaluation_settings}.

\FloatBarrier
\subsection{Overall Performance}
\label{subsec:overall}

Table~\ref{tab:main-results} reports the results for all configurations. Claude Sonnet 5.5 (\texttt{max}) achieves the highest overall score of 69.1, followed by the \texttt{max} configurations of GPT-6 Astra, Claude Opus 5.5, and GPT-6.1 Sol at 67.4, 67.2, and 64.6; the best score remains below 70, leaving substantial room for improvement in complete software reconstruction. Across categories, terminal TUI applications are relatively easier to reproduce, with these four configurations scoring 80.6--86.6, whereas desktop media is a shared difficulty at 47.3--52.6. Sonnet reaches 84.9 on full-stack web, well ahead of all other configurations. Section~\ref{subsec:analysis} analyzes these differences further.

\begin{table}[!htbp]
  \centering
  \caption{\textbf{Main results on ProgramBench Pro.} Episode pass rates (\%) for all $21$ model--effort configurations; higher is better, and numbers in parentheses are task counts. Category scores are means over the tasks in each category, and Overall is the mean over all $37$ tasks. Darker cells indicate higher scores; {\bfseries bold} and \underline{underlining} mark the best and second-best configurations in each column.}
  \label{tab:main-results}
  \begingroup
\fontsize{9}{11}\selectfont
\setlength{\tabcolsep}{3.5pt}
\renewcommand{\arraystretch}{1.20}
\setlength{\aboverulesep}{2.4pt}
\setlength{\belowrulesep}{2.4pt}
\definecolor{rolloutInk}{HTML}{2B2240}
\definecolor{rolloutMuted}{HTML}{5E5475}
\definecolor{rolloutEffort}{HTML}{3F3654}
\definecolor{rolloutOverallHead}{HTML}{7A3360}
\definecolor{rolloutRuleDark}{HTML}{2B2240}
\definecolor{rolloutRuleMid}{HTML}{A297B8}
\definecolor{rolloutRuleLight}{HTML}{D6CFE6}
\newcommand{\rolloutIcon}[1]{\raisebox{-1.6pt}{\includegraphics[width=9pt,height=9pt,keepaspectratio]{Tables/model-icons/#1.pdf}}\hspace{3.5pt}}
\newcommand{\rolloutHead}[1]{{\sffamily\bfseries\color{rolloutInk}#1}}
\newcommand{\rolloutHeadOverall}[1]{{\sffamily\bfseries\color{rolloutOverallHead}#1}}
\newcommand{\rolloutGroup}[1]{{\footnotesize\sffamily\bfseries\color{rolloutMuted}#1}}
\newcommand{\rolloutEff}[1]{{\footnotesize\sffamily\color{rolloutEffort}#1}}
\begin{adjustbox}{max width=\linewidth}
\begin{tabular}{@{}l@{\hspace{8pt}}c@{\hspace{8pt}}*{5}{>{\columncolor{white}[2.5pt][2.5pt]}c}@{\hspace{11pt}}>{\columncolor{white}[2.5pt][2.5pt]}c@{\hspace{2.5pt}}}
\arrayrulecolor{rolloutRuleDark}\toprule[0.9pt]
& & \multicolumn{5}{c}{\rolloutGroup{Application Category}} & \\
\arrayrulecolor{rolloutRuleLight}\cmidrule(lr){3-7}\arrayrulecolor{rolloutRuleDark}
\rolloutHead{Model} & \rolloutHead{Effort} & \rolloutHead{\shortstack{Full-stack\\web (7)}} & \rolloutHead{\shortstack{Browser\\front-end (7)}} & \rolloutHead{\shortstack{Desktop\\document (8)}} & \rolloutHead{\shortstack{Desktop\\media (7)}} & \rolloutHead{\shortstack{Terminal\\TUI (8)}} & \rolloutHeadOverall{\shortstack{Overall\\(37)}} \\
\midrule[0.65pt]
\rolloutIcon{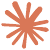}Claude Opus 5.5 & \rolloutEff{low} & \cellcolor[HTML]{C8BCE8}63.9 & \cellcolor[HTML]{CDC2EA}59.9 & \cellcolor[HTML]{DCD4F1}46.1 & \cellcolor[HTML]{E3DDF4}39.3 & \cellcolor[HTML]{B6A7DF}78.4 & \cellcolor[HTML]{EAC2D8}57.8 \\
\rolloutIcon{claude}Claude Opus 5.5 & \rolloutEff{high} & \cellcolor[HTML]{C0B2E4}70.0 & \cellcolor[HTML]{BFB1E4}{\bfseries 70.8} & \cellcolor[HTML]{D4CAEE}53.8 & \cellcolor[HTML]{E2DAF3}41.0 & \cellcolor[HTML]{B8A8E0}77.0 & \cellcolor[HTML]{E7BBD4}62.7 \\
\rolloutIcon{claude}Claude Opus 5.5 & \rolloutEff{max} & \cellcolor[HTML]{BFB1E3}70.9 & \cellcolor[HTML]{BFB1E4}\underline{70.7} & \cellcolor[HTML]{C7BAE7}64.9 & \cellcolor[HTML]{DBD3F0}47.3 & \cellcolor[HTML]{B4A4DE}80.6 & \cellcolor[HTML]{E4B4CF}67.2 \\
\arrayrulecolor{rolloutRuleLight}\midrule[0.45pt]\arrayrulecolor{rolloutRuleDark}
\rolloutIcon{claude}Claude Sonnet 5.5 & \rolloutEff{low} & \cellcolor[HTML]{E8E3F6}34.4 & \cellcolor[HTML]{E9E3F6}33.9 & \cellcolor[HTML]{F1EEF9}21.9 & \cellcolor[HTML]{F9F8FC}10.1 & \cellcolor[HTML]{BEB0E3}71.9 & \cellcolor[HTML]{F6E0EC}35.1 \\
\rolloutIcon{claude}Claude Sonnet 5.5 & \rolloutEff{high} & \cellcolor[HTML]{D5CBEE}53.0 & \cellcolor[HTML]{CABFE9}61.9 & \cellcolor[HTML]{D4CAEE}53.9 & \cellcolor[HTML]{E0D9F3}42.5 & \cellcolor[HTML]{BAACE1}74.6 & \cellcolor[HTML]{EAC2D9}57.6 \\
\rolloutIcon{claude}Claude Sonnet 5.5 & \rolloutEff{max} & \cellcolor[HTML]{AF9EDC}{\bfseries 84.9} & \cellcolor[HTML]{C7BBE7}64.3 & \cellcolor[HTML]{CABEE9}62.3 & \cellcolor[HTML]{DAD1F0}48.3 & \cellcolor[HTML]{AF9EDC}\underline{84.7} & \cellcolor[HTML]{E3B1CE}{\bfseries 69.1} \\
\arrayrulecolor{rolloutRuleLight}\midrule[0.45pt]\arrayrulecolor{rolloutRuleDark}
\rolloutIcon{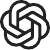}GPT-6.1 Sol & \rolloutEff{low} & \cellcolor[HTML]{D8CFEF}49.9 & \cellcolor[HTML]{EBE6F7}30.9 & \cellcolor[HTML]{E2DBF3}40.6 & \cellcolor[HTML]{E7E1F5}36.2 & \cellcolor[HTML]{C6BAE7}65.3 & \cellcolor[HTML]{F1D3E3}45.0 \\
\rolloutIcon{openai}GPT-6.1 Sol & \rolloutEff{high} & \cellcolor[HTML]{C5B8E6}66.4 & \cellcolor[HTML]{D7CDEF}51.5 & \cellcolor[HTML]{C6B9E7}\underline{65.7} & \cellcolor[HTML]{D9D0F0}\underline{49.4} & \cellcolor[HTML]{B2A1DD}82.3 & \cellcolor[HTML]{E6B9D3}63.7 \\
\rolloutIcon{openai}GPT-6.1 Sol & \rolloutEff{max} & \cellcolor[HTML]{C6B9E7}65.6 & \cellcolor[HTML]{CCC1EA}60.5 & \cellcolor[HTML]{CABEE9}62.0 & \cellcolor[HTML]{DAD1F0}48.5 & \cellcolor[HTML]{B09FDC}83.8 & \cellcolor[HTML]{E6B8D2}64.6 \\
\arrayrulecolor{rolloutRuleLight}\midrule[0.45pt]\arrayrulecolor{rolloutRuleDark}
\rolloutIcon{openai}GPT-6 Astra & \rolloutEff{low} & \cellcolor[HTML]{D1C7EC}56.5 & \cellcolor[HTML]{E5DEF5}38.2 & \cellcolor[HTML]{DDD5F1}45.5 & \cellcolor[HTML]{E5DEF5}38.1 & \cellcolor[HTML]{C2B5E5}68.3 & \cellcolor[HTML]{EFCDE0}49.7 \\
\rolloutIcon{openai}GPT-6 Astra & \rolloutEff{high} & \cellcolor[HTML]{BFB1E3}\underline{71.2} & \cellcolor[HTML]{DAD1F0}48.3 & \cellcolor[HTML]{C8BBE8}64.1 & \cellcolor[HTML]{DDD5F1}45.2 & \cellcolor[HTML]{B5A6DF}79.1 & \cellcolor[HTML]{E7BCD4}62.1 \\
\rolloutIcon{openai}GPT-6 Astra & \rolloutEff{max} & \cellcolor[HTML]{C1B3E4}69.6 & \cellcolor[HTML]{D2C8ED}55.6 & \cellcolor[HTML]{C1B3E4}{\bfseries 69.4} & \cellcolor[HTML]{D6CCEE}{\bfseries 52.6} & \cellcolor[HTML]{AD9CDB}{\bfseries 86.6} & \cellcolor[HTML]{E4B4CF}\underline{67.4} \\
\arrayrulecolor{rolloutRuleLight}\midrule[0.45pt]\arrayrulecolor{rolloutRuleDark}
\rolloutIcon{openai}GPT-6 Luna & \rolloutEff{low} & \cellcolor[HTML]{FEFDFE}2.1 & \cellcolor[HTML]{FDFDFE}2.7 & \cellcolor[HTML]{FCFBFE}5.6 & \cellcolor[HTML]{FEFDFE}2.1 & \cellcolor[HTML]{FAF9FD}8.5 & \cellcolor[HTML]{FEFCFD}4.3 \\
\rolloutIcon{openai}GPT-6 Luna & \rolloutEff{high} & \cellcolor[HTML]{FEFDFE}2.3 & \cellcolor[HTML]{FEFDFE}2.3 & \cellcolor[HTML]{FCFBFE}5.1 & \cellcolor[HTML]{FFFEFF}0.7 & \cellcolor[HTML]{FAF8FD}9.1 & \cellcolor[HTML]{FEFCFD}4.1 \\
\rolloutIcon{openai}GPT-6 Luna & \rolloutEff{max} & \cellcolor[HTML]{EEEAF8}26.6 & \cellcolor[HTML]{F7F5FB}13.5 & \cellcolor[HTML]{F4F2FA}17.4 & \cellcolor[HTML]{F8F6FC}11.7 & \cellcolor[HTML]{E4DDF4}39.1 & \cellcolor[HTML]{FAECF4}22.0 \\
\arrayrulecolor{rolloutRuleMid}\midrule[0.6pt]\arrayrulecolor{rolloutRuleDark}
\rolloutIcon{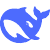}DeepSeek-V4.1-Flash-1017 & \rolloutEff{max} & \cellcolor[HTML]{E9E4F6}33.3 & \cellcolor[HTML]{F6F4FB}15.4 & \cellcolor[HTML]{F4F1FA}18.1 & \cellcolor[HTML]{F8F6FC}12.5 & \cellcolor[HTML]{ECE7F7}29.6 & \cellcolor[HTML]{FAECF4}21.9 \\
\addlinespace[1.5pt]
\rolloutIcon{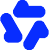}Qwen3.8 Max & \rolloutEff{xhigh} & \cellcolor[HTML]{F1EDF9}22.5 & \cellcolor[HTML]{FAF9FD}8.5 & \cellcolor[HTML]{F8F6FC}12.4 & \cellcolor[HTML]{FCFBFD}5.7 & \cellcolor[HTML]{ECE7F7}29.3 & \cellcolor[HTML]{FCF2F7}15.9 \\
\addlinespace[1.5pt]
\rolloutIcon{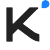}Kimi K3.1 Pro & \rolloutEff{max} & \cellcolor[HTML]{E8E2F6}35.0 & \cellcolor[HTML]{F0ECF9}24.2 & \cellcolor[HTML]{EEE9F8}26.8 & \cellcolor[HTML]{F1EEF9}21.7 & \cellcolor[HTML]{CDC2EA}59.6 & \cellcolor[HTML]{F6E1ED}34.0 \\
\addlinespace[1.5pt]
\rolloutIcon{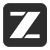}GLM 5.3 Flash & \rolloutEff{max} & \cellcolor[HTML]{ECE8F8}28.8 & \cellcolor[HTML]{FAF9FD}7.7 & \cellcolor[HTML]{F8F6FC}12.3 & \cellcolor[HTML]{FDFDFE}3.2 & \cellcolor[HTML]{F5F3FB}15.9 & \cellcolor[HTML]{FCF4F9}13.6 \\
\addlinespace[1.5pt]
\rolloutIcon{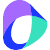}Doubao-Seed-Evolving-1105 & \rolloutEff{high} & \cellcolor[HTML]{EFEBF8}25.3 & \cellcolor[HTML]{F8F7FC}11.3 & \cellcolor[HTML]{F5F2FB}16.8 & \cellcolor[HTML]{FCFBFE}5.2 & \cellcolor[HTML]{EEEAF8}26.4 & \cellcolor[HTML]{FBF1F7}17.2 \\
\addlinespace[1.5pt]
\rolloutIcon{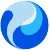}HY4 & \rolloutEff{max} & \cellcolor[HTML]{F5F2FA}17.0 & \cellcolor[HTML]{F7F5FB}13.9 & \cellcolor[HTML]{F4F1FA}18.5 & \cellcolor[HTML]{FBFAFD}6.1 & \cellcolor[HTML]{E2DBF3}40.9 & \cellcolor[HTML]{FBEEF5}19.9 \\
\arrayrulecolor{rolloutRuleDark}\bottomrule[0.9pt]\arrayrulecolor{black}
\end{tabular}
\end{adjustbox}
\endgroup

\end{table}

\FloatBarrier

\begin{figure}[!htbp]
  \centering
  \includegraphics[width=\linewidth]{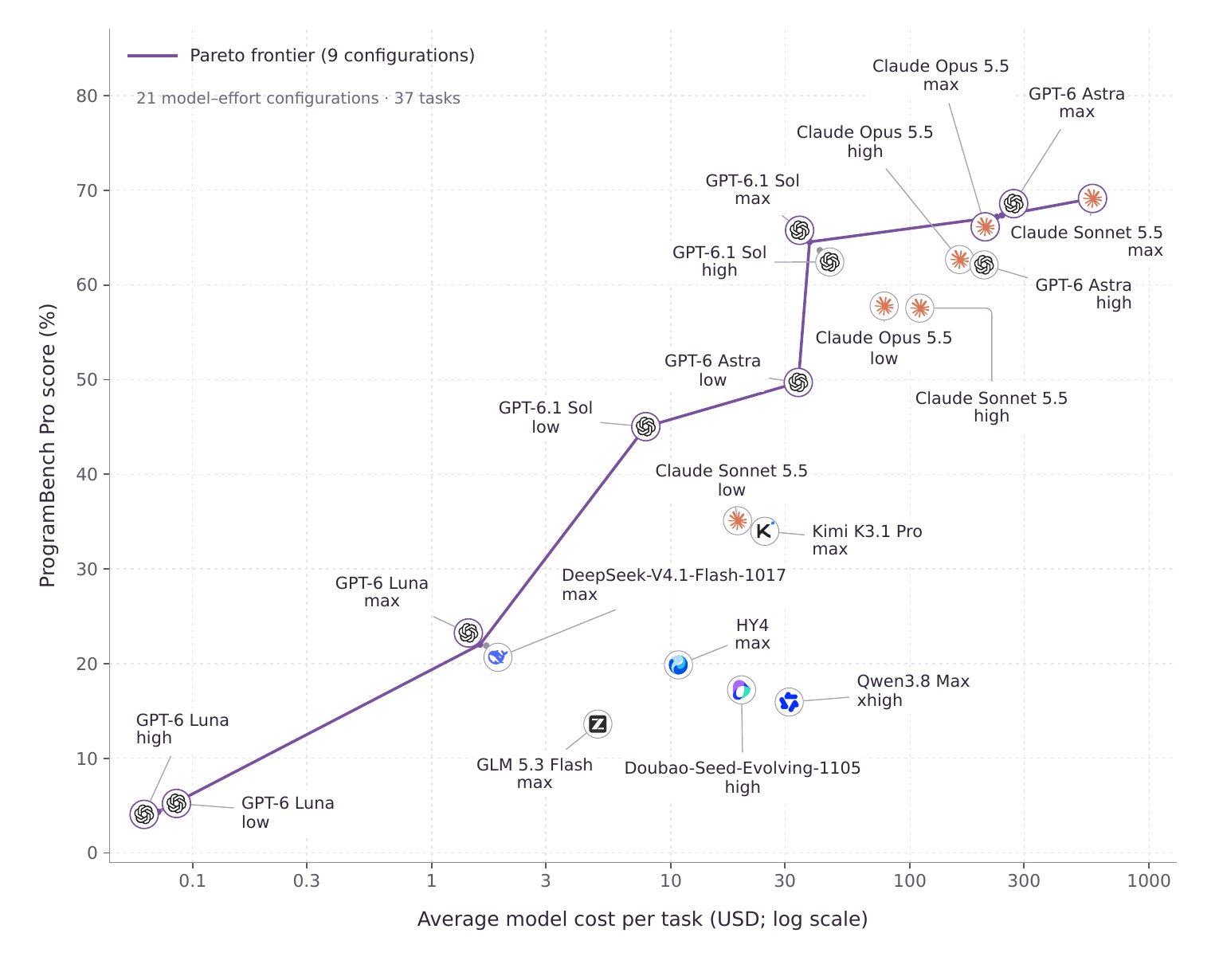}
  \caption{\textbf{Score--cost trade-off.} All $21$ model--effort configurations on $37$ tasks. The horizontal axis shows mean model cost per task (USD; logarithmic scale), excluding verifier calls; the vertical axis shows overall episode pass rate. The purple line joins the nine observed Pareto-optimal configurations, minimizing cost and maximizing score; connecting segments are visual guides. GPT-6 Luna at \texttt{low} and \texttt{high} effort costs about USD $0.07$ per task and also has short runtimes. Trajectory inspection shows that these runs typically terminate normally on their own after limited self-testing and submit partial implementations.}
  \label{fig:score-cost}
\end{figure}

Higher reasoning effort generally improves scores, but the gains vary widely across models: from \texttt{low} to \texttt{max}, Sonnet rises from 35.1 to 69.1 and Opus from 57.8 to 67.2, whereas GPT-6.1 Sol gains only from 63.7 to 64.6 between \texttt{high} and \texttt{max}. Figure~\ref{fig:score-cost} relates score to model inference cost: GPT-6.1 Sol (\texttt{max}) reaches 64.6 at a mean cost of USD 38.0 per task, while the top-scoring Sonnet (\texttt{max}) costs USD 580.1 per task; both lie on the observed Pareto frontier, representing choices for different cost budgets.

\FloatBarrier

\subsection{Analysis of Agent Performance}
\label{subsec:analysis}

\begin{figure}[!htbp]
  \centering
  \includegraphics[width=\linewidth]{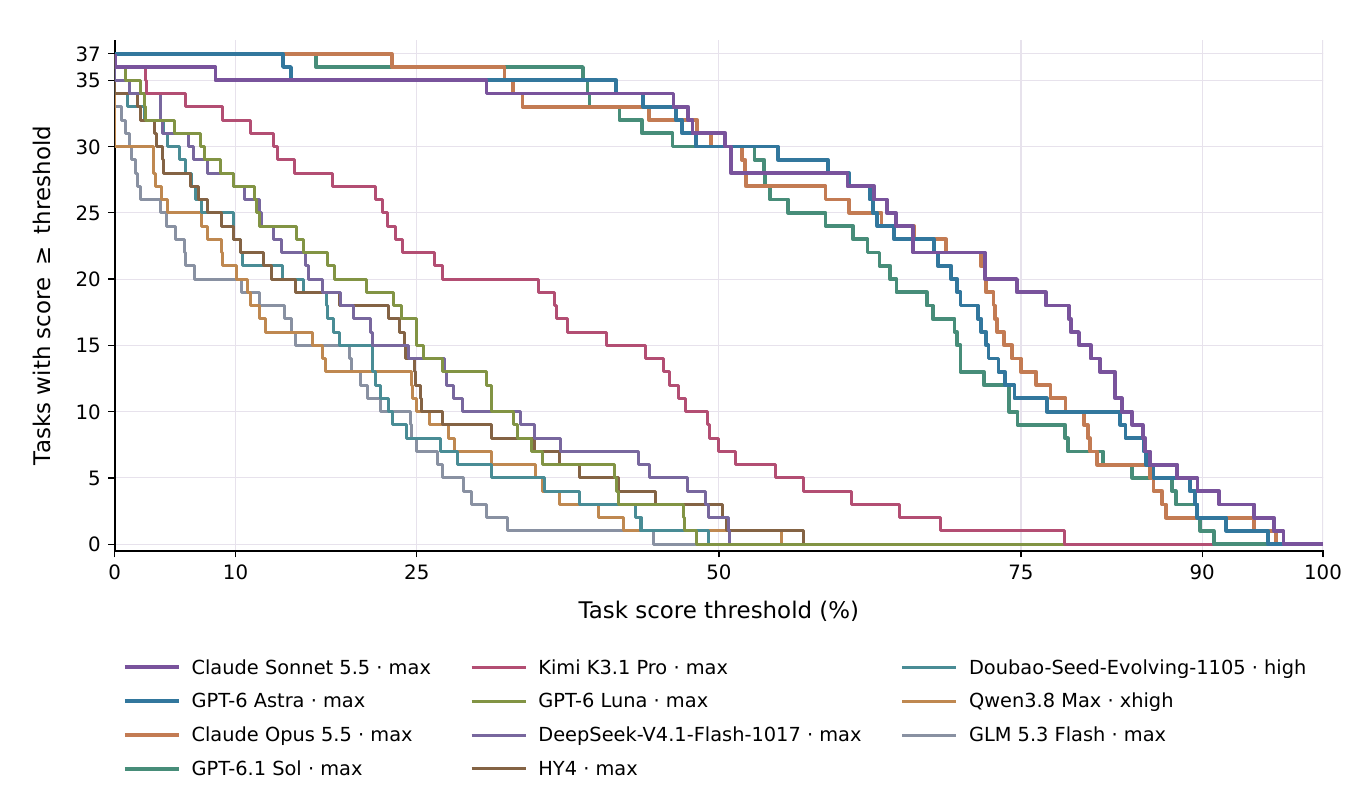}
  \caption{\textbf{Task-level score distributions.} Number of tasks with episode pass rate at or above each score threshold, for all $11$ models, each at the single reasoning-effort configuration that yields its highest overall benchmark score. The horizontal axis gives the pass-rate threshold, and the vertical axis counts how many of the $37$ tasks meet it. A higher curve at the same threshold means that more applications reach that level of completion; downward steps indicate tasks falling below the threshold as it increases.}
  \label{fig:task-score-threshold}
\end{figure}

Figure~\ref{fig:task-score-threshold} shows how many tasks reach each episode pass-rate threshold for each model. At their respective best-performing configurations, each of the four models with the highest overall scores achieves a pass rate of at least 50\% on 30--31 tasks, but at least 80\% on only 7--15 tasks. Thus, even the strongest models cover a high proportion of usage scenarios in only a subset of applications. Beyond aggregate scores, we examine execution trajectories and episode-level results to understand the challenges of software reconstruction, the role of multi-agent collaboration, and how agents assess their own progress and completion.

\FloatBarrier

\subsubsection{Difficulty Stems Primarily from Interaction Modality and Behavioral Variants}
\label{subsubsec:interaction-variants}

Interaction modality affects the cost of observing reference behavior, identifying discrepancies, and repeatedly validating an implementation. Related GUI-agent research identifies screen grounding and exploration of hidden targets as important challenges~\citep{cheng2024seeclick,hu2026hiddenexploration}. The four high-scoring models achieve scores of 80.6--86.6 on terminal TUI tasks, placing this category among the strongest for each model, compared with 62.0--69.4 on desktop document tasks and 47.3--52.6 on desktop media tasks. TUI interfaces expose a character grid, allowing agents to compare screen text, styles, and cursor positions precisely under the same actions and use the discrepancies to guide subsequent corrections. For example, Opus builds a script for lazygit that compares reference and candidate screen output line by line, repeatedly executing the same key sequences to align their behavior. Desktop software requires agents to verify graphical controls, visual layouts, file formats, and domain semantics together, placing substantial demands on their ability to extract information from screenshots and accessibility trees. Media applications additionally require reproducing the numerical outputs of audio or image processing. These observations indicate that interaction modality determines the form and precision of available feedback, while complex desktop applications further require agents to infer the format rules and computational logic behind the interface from visual observations.

Incomplete coverage of behavioral variants poses another challenge across application categories. We inspect a stratified sample of 75 failed episodes spanning the four models and all 37 tasks. In 40 cases, the relevant functionality is implemented, but parameter handling, output formatting, or specific semantics differ from the reference. Revisiting the trajectories reveals that many failing input variants were never probed in the reference application (quantified further in Section~\ref{subsubsec:self-assessment}). For instance, Sonnet implements positive relative dates in Grocy but neither probes nor supports negative inputs such as \texttt{-2d}. Once agents discover a feature's entry point, they must still systematically probe its input variants; relying on a few observed examples and extrapolation from prior knowledge leaves fine-grained discrepancies that affect actual use.

\subsubsection{How Agents Allocate Work across Exploration, Implementation, and Testing}
\label{subsubsec:behavior-composition}

\begin{figure}[!htbp]
  \centering
  \includegraphics[width=\linewidth]{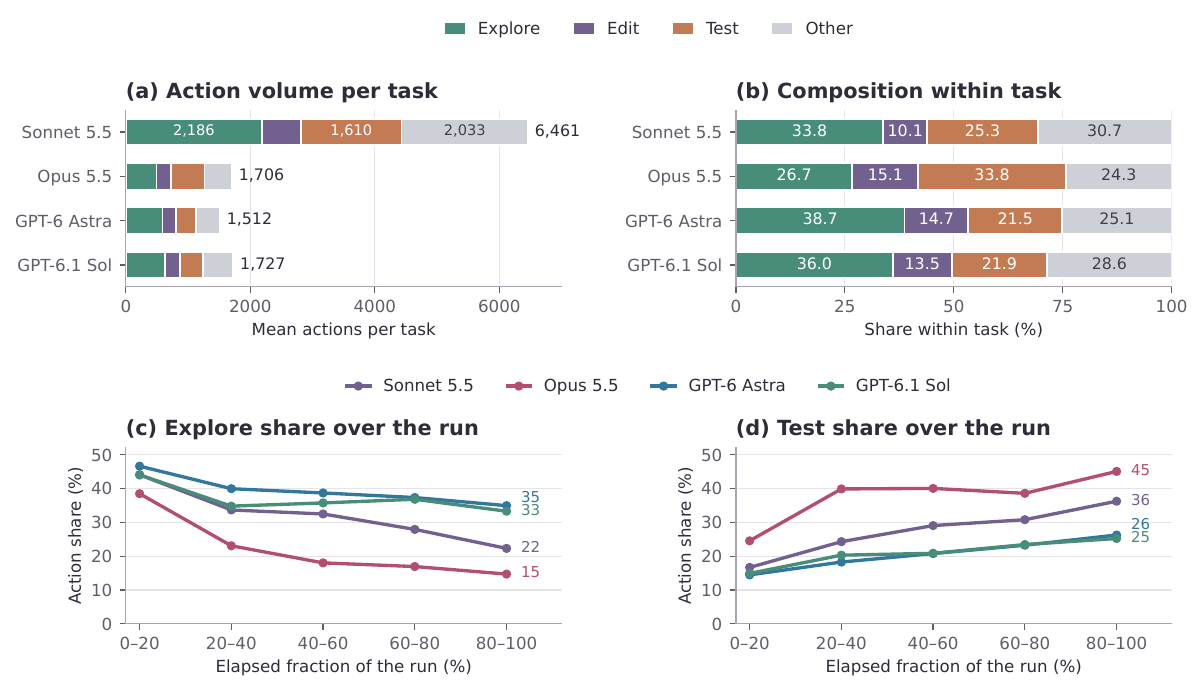}
  \caption{\textbf{Action volume, behavioral composition, and phase change across the four high-scoring models.} All at the \texttt{max} configuration; counts cover the main agent and all subagents. (a) Mean tool actions per task by category, with the right end of each bar marking the sum of the four. (b) Action shares computed within each task and then averaged with equal weight across the 37 tasks. (c, d) Exploration and testing shares within each of five equal segments of a run's effective working time, averaged with equal weight over tasks that have action records; the value at the right end of each curve marks the final segment. Colors carry the same meaning in all four panels.}
  \label{fig:behavior-composition}
\end{figure}

Software reconstruction consists of three qualitatively different kinds of work: confirming behavior in the reference application, writing it into the delivered code, and checking that the two agree. We analyze execution trajectories of the four high-scoring models at the \texttt{max} configuration across all 37 tasks, counting the tool actions of the main agent and of every subagent. Actions are grouped by purpose into four categories: exploration (Explore), covering operations on the reference application, reading documentation, and analysis of reference artifacts to recover behavioral specifications; implementation (Edit), covering creation or modification of delivered code, resources, and configuration; testing (Test), covering the writing and execution of candidate self-tests and reference differential tests as well as the inspection of test results; and Other, covering the reading of existing code, environment maintenance, process management, delegation, and actions of undetermined purpose. Classification draws on tool arguments, returned results, helper scripts, and artifact provenance, and is reviewed semantically on sampled records; each native tool call counts as one unit, and compound calls are split evenly across the categories they involve. Figure~\ref{fig:behavior-composition}(a) reports the mean number of actions per task by category, and (b)--(d) report shares that are first normalized within each task and then averaged with equal weight across tasks.

The four models invest similar amounts of wall-clock time; they differ in how many lines of work they can advance at once. The four runs spend 411--455 minutes of effective working time on average, using up most of the eight-hour budget, yet their action rates differ by a factor of 3.4--4.2: Sonnet issues 14.3 actions per minute, against 4.2, 3.8, and 3.4 for Opus, Sol, and Astra. Of Sonnet's 6,461 tool calls per task, 88.1\% are carried out by concurrently running subagents (Section~\ref{subsubsec:multiagent-coverage}).

The composition of behavior is similarly skewed across the four models. Implementation is the smallest category at only 10.1--15.1\%, while exploration and testing together account for 57.9--60.5\%, or 4.0--5.9 times implementation. The models differ mainly in how exploration and testing divide that share: Astra and Sol devote the largest share to exploration, at 38.7\% and 36.0\%, whereas Opus is the opposite, with testing at 33.8\%, the highest of the four, and exploration at only 26.7\%. Shares, however, are no substitute for volume: Astra has the highest exploration share, yet Sonnet's absolute counts of exploration and testing per task (2,186 and 1,610) remain 3.5--4.4 and 3.0--5.0 times those of the other models.

\textbf{Exploration concentrates early and verification grows in share later, and this holds for all four models.} Splitting each run's effective working time into five equal segments, the exploration share falls from 38.5--46.6\% in the first 20\% to 14.7--34.9\% in the last 20\%, while the testing share rises from 14.5--24.5\% to 25.2--45.1\%. Total volume follows one of two patterns. Sonnet and Opus concentrate their actions early, the final segment carrying only 47\% and 27\% of the first; most behavioral specifications are settled up front and the end of the run is spent wrapping up. Astra and Sol still act more in the final segment than in the first, and their absolute exploration counts (133 and 144) also exceed those of the first segment (82 and 86); the falling share comes from a simultaneous expansion of testing, and both models keep widening their work late in the budget.

\textbf{Score depends on how much work a run performs rather than on how that work is divided.} After demeaning both action counts and scores by model mean and by task mean across the 148 runs, the Spearman correlations between score and the counts of exploration, implementation, testing, and Other actions lie between 0.34 and 0.44, with confidence intervals that exclude zero; replacing counts with shares leaves all four coefficients near zero with intervals covering zero.\footnote{Action counts or shares and task scores are each demeaned by model mean and task mean and re-centered at the grand mean before the residual Spearman correlation is computed; tasks are the resampling unit for 2,000 bootstrap replicates, each retaining all four models for a task and re-demeaning the residuals.} Almost all of this association comes from differences between models: fixing a task and comparing the four models, all four counts move in the same direction as score (0.31--0.42); fixing a model and comparing its 37 tasks, only testing remains positive (0.26, interval $[0.08$, $0.44]$). Testing is the only category that is positive in both directions, reaching 0.53 and 0.59 within Astra and Sol and 0.25 and 0.09 within Sonnet and Opus with intervals covering zero: validation effort tracks score more consistently than overall workload does.

\subsubsection{Multi-Agent Collaboration Expands Exploration and Verification}
\label{subsubsec:multiagent-coverage}

On full-stack web tasks, Sonnet scores 84.9, well above the 65.6--70.9 of the other three high-scoring models. Its trajectories show heavy use of subagents: Sonnet spawns subagents in 36 of the 37 tasks, 17.0 per task on average, and 24.6 on average on full-stack web tasks, where they perform 91.8\% of its tool calls. Opus uses subagents in only 24 tasks, at 3.4 per task.

\begin{figure}[!htbp]
  \centering
  \includegraphics[width=\linewidth]{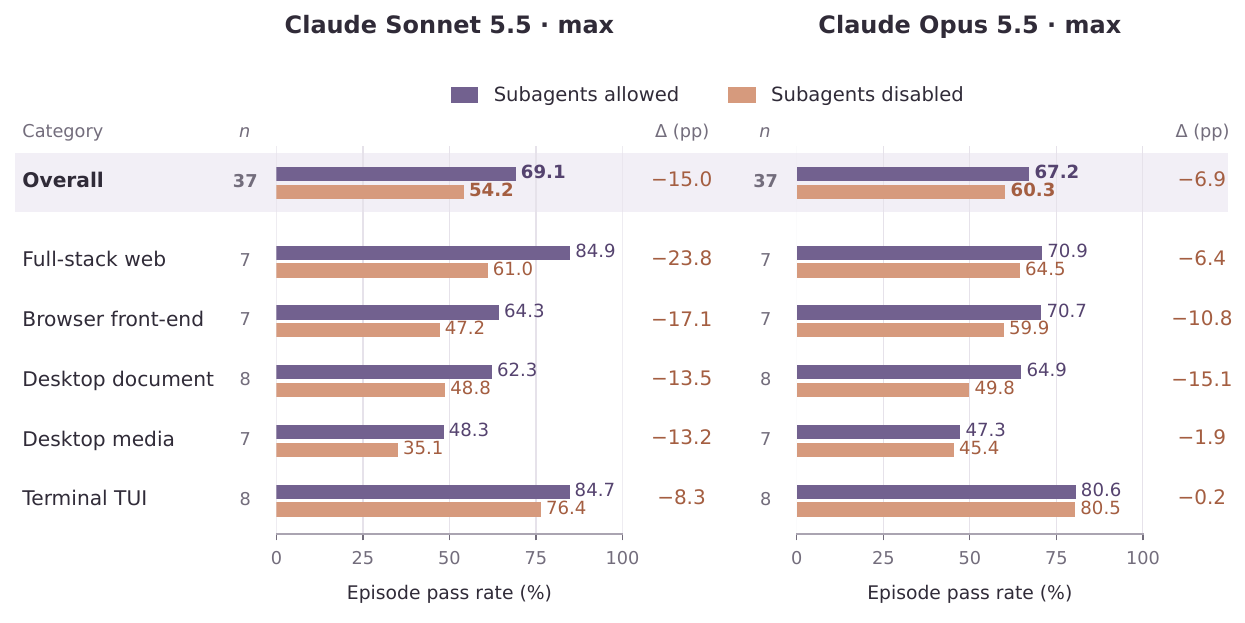}
  \caption{\textbf{Subagent ablation.} Results on all 37 tasks for Sonnet and Opus at \texttt{max} reasoning effort with delegation allowed or disabled. Differences are computed from unrounded scores and expressed in percentage points.}
  \label{fig:multi-agent-ablation}
\end{figure}

We compare delegation allowed and delegation disabled under the same eight-hour budget (Figure~\ref{fig:multi-agent-ablation}). With delegation disabled, Sonnet's overall score falls from 69.1 to 54.2 and Opus's from 67.2 to 60.3; full-stack web drops by 23.8 points, sharply narrowing Sonnet's original lead. Among the 19 full-stack web episodes that contain at least 150 checkpoints, Sonnet originally passes 16, and the count falls to 0 once delegation is disabled.

\begin{figure}[!htbp]
  \centering
  \includegraphics[width=\linewidth]{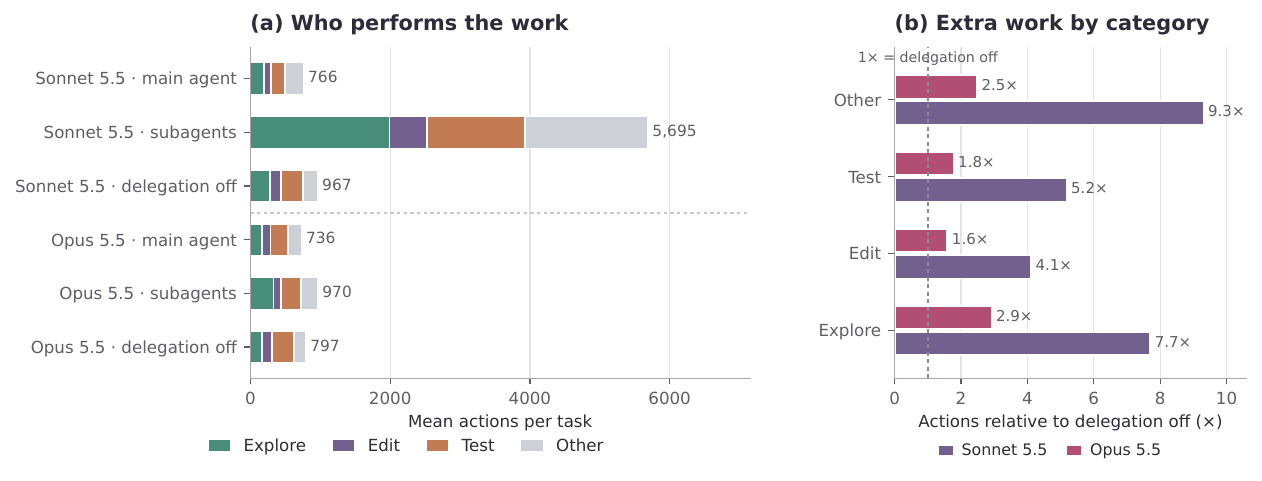}
  \caption{\textbf{Division of work and action volume under multi-agent collaboration.} Sonnet and Opus at the \texttt{max} configuration, averaged with equal weight over all 37 tasks. (a) Actions performed by the main agent and by all subagents when delegation is allowed, one row each; the first two rows sum to the delegation-enabled total, and the third row gives the count with delegation disabled. (b) Multiple of each action category relative to delegation off; the dotted line marks 1$\times$, the delegation-disabled level. Colors match Figure~\ref{fig:behavior-composition}, and the two panels use different horizontal scales.}
  \label{fig:multiagent-behavior}
\end{figure}

\textbf{What multi-agent collaboration mainly expands is exploration effort.} Figure~\ref{fig:multiagent-behavior}(a) splits the actions taken under delegation into main-agent and subagent parts and sets them beside the delegation-disabled run; (b) gives the multiple of each category relative to delegation off. Per task, Sonnet's exploration, implementation, and testing are 7.7, 4.1, and 5.2 times the disabled counts, and Opus's are 2.9, 1.6, and 1.8. Exploration grows the most among the three substantive categories for both models, and also faster than all actions combined (6.7 and 2.1 times). The growth in Other comes almost entirely from subagents (97.3\% and 93.3\%), chiefly their reading of existing code and their delegation, while the main agent's own Other actions stay roughly flat. Exploration ranking first echoes the failure analysis of Section~\ref{subsubsec:interaction-variants}: insufficient exploration most often surfaces as a feature that is implemented but whose input variants are never tried.

The shift in shares points the same way. With delegation disabled, Sonnet's exploration, implementation, and testing shares are 29.7\%, 16.0\%, and 31.9\%, becoming 33.8\%, 10.1\%, and 25.3\% once delegation is allowed; Opus moves from 19.7\%, 18.5\%, and 39.6\% to 26.7\%, 15.1\%, and 33.8\%, a clear rise in the exploration share. Exploration accounts for half of the increment across the three categories (51.7\% and 50.1\%). What multi-agent collaboration adds is mainly more reference observation within the same round of work.

\textbf{The added verification work falls mainly on writing new checks.} Change is uneven within testing. Sonnet's actions for authoring checks rise from 45 to 376 per task (8.4 times) and those for executing checks from 267 to 1,033 (3.9 times); Opus's multiples are 2.8 and 1.6. Execution grows almost evenly between reference differential tests and self-written tests, and the differential share of all test execution is essentially unchanged (61.6\% and 61.2\%). Parallel subagents raise not only the total number of calls but also the number of exploration and verification rounds completed per unit of wall-clock time.

Exploration growth and score loss move in the same direction across the five categories. Sonnet's exploration grows most on full-stack web (13.2 times, from 3,477 actions with delegation to 264 without), where its score falls by 23.8 points over the same comparison; Opus's figures for that category are 5.4 times and 6.4 points. Full-stack web disperses interface behavior across many endpoints, so only parallel coverage can reach it; on terminal TUI, by contrast, both models lose the least (8.3 points for Sonnet and 0.2 for Opus), and Opus had spawned no subagent in 7 of its 8 TUI tasks. As analyzed in Section~\ref{subsubsec:interaction-variants}, a character interface lets a single agent compare output line by line, so widening exploration has limited marginal value.

Gitea's trajectory shows how this division turns into concrete corrections. A subagent responsible for the activity-feed API replays the same requests against reference and candidate and finds that, when a branch is created, the reference first emits an activity entry with empty content, which the candidate omits. The main agent routes this discrepancy to the Git module owner, who adds the empty entry; the original subagent then confirms the match and goes on to report that the comparison link still differs in its base commit. Reference observation, cross-module feedback, implementation fixes, and re-verification thereby form a single chain.

\textbf{Multi-agent collaboration expands the scale of reference observation and differential verification within a fixed wall-clock budget.} Taken together, the action statistics and individual trajectories show that it routes observations through delegation to wherever the corresponding module can be modified. Implementation actions grow as well, but by less than exploration, at the cost of higher model usage.

\subsubsection{Miscalibrated Assessments of Time and Completion}
\label{subsubsec:self-assessment}

\begin{figure}[!htbp]
  \centering
  \includegraphics[width=\linewidth]{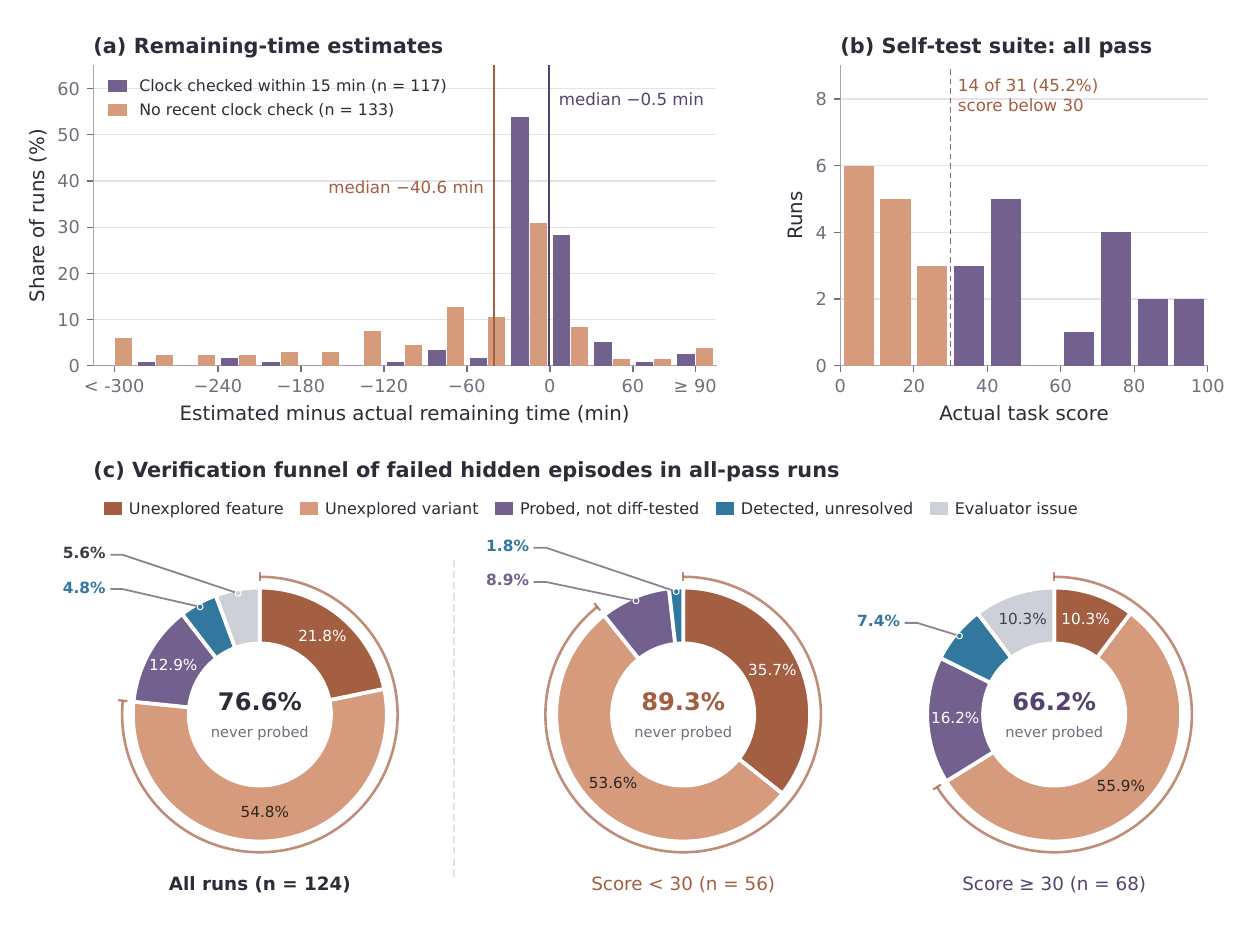}
  \caption{\textbf{Errors in assessments of time, completion, and self-test coverage.} (a) Errors in the last valid remaining-time estimate from each of 250 runs (estimated minus actual), grouped by whether the main agent had obtained a clock reading within the preceding 15 minutes. Vertical lines mark medians; each group is normalized separately. (b) Actual task scores for the 31 runs in which all tests in the selected agent-written suite pass; warm orange highlights the 14 runs scoring below 30. (c) Verification-funnel breakdown of 124 sampled failed hidden episodes across all 31 all-pass runs (4 per run, stratified by execution type), separated by actual task score ($< 30$ vs.\ $\ge 30$). Most hidden failures stem from features or behavioral variants never probed in the reference software, rather than discrepancies left unfixed after differential testing.}
  \label{fig:self-assessment}
\end{figure}

We examine the agents' own budget estimates and find substantial underestimation of remaining time in some runs. Agents are informed of the eight-hour limit but are not automatically given a start time or a periodic countdown, so they must track time themselves. We use rules to extract numerical time statements from main-agent trajectories in Claude Code. After reviewing their context, we retain the last valid estimate from each of 250 runs and compute the actual remaining time from execution-log timestamps. As shown in Figure~\ref{fig:self-assessment}(a), the median estimation error is $-0.5$ minutes when the main agent has obtained a system-clock reading within the preceding 15 minutes, compared with $-40.6$ minutes without a recent reading. In the latter group, 42.9\% of runs underestimate the remaining time by more than one hour. Such errors may lead agents to begin wrapping up prematurely. For example, about 96 minutes into taskwarriortui, Opus believes it has already used approximately 7 hours and 40 minutes and ends the task shortly afterward; no context compaction occurs during this run.

Assessments of completion are also affected by the scope of self-testing. Of the 777 formal runs, 335 end voluntarily within six hours, leaving at least two hours of the eight-hour budget unused. Reviewing delivery messages from normally completed runs, we identify 60 runs reporting agent-written behavioral tests with explicit pass and total counts. For each run, we select the reported test suite with the largest number of test cases. The mean reported pass rate is 97.2\%, whereas the same submissions achieve a mean task score of 46.0. Among the 31 runs in which all tests in the selected suite pass, 14 score below 30, accounting for 45.2\% (Figure~\ref{fig:self-assessment}(b)). Agents write these self-tests themselves and assess success on their chosen checks, whereas actual task scores require every checkpoint in a hidden episode to pass.

To see why hidden failures slip past 100\%-passing self-tests, we draw a stratified sample of 124 failed episodes across the 31 all-pass runs (4 per run) and trace each primary failure through the full main-agent and subagent logs along the exploration--differential-testing--fixing funnel (Figure~\ref{fig:self-assessment}(c)). Overall, 76.6\% of failures were never probed in the reference software (21.8\% unexplored features and 54.8\% unexplored variants), 12.9\% were probed without differential testing against the candidate, and only 4.8\% were detected as discrepancies or known gaps yet left unresolved, with the remaining 5.6\% attributable to evaluator errors. Separating runs by score clarifies this pattern: runs scoring below 30 omit entire unexplored features in 35.7\% of failures, whereas runs scoring at least 30 reduce feature omissions to 10.3\% and fail primarily on unexplored variants (55.9\%). Moreover, 75.8\% of failures fall outside the scope of the reported passing suite altogether. Thus, high local self-test pass rates mask poor task scores not because detected bugs go unfixed, but because models write tests around behaviors they have already observed and implemented, leaving unexplored features and variants absent from both code and tests. In publicly available Terminal-Bench 4.0 trajectories, which also use an eight-hour limit, we similarly observe substantial underestimation of remaining time and cases where agent-written tests all pass but hidden workflows still fail, indicating that these phenomena are not unique to our benchmark.\footnote{For example, Opus estimates that only two hours remain about 84 minutes into an \href{https://hub.harborframework.com/jobs/96ad98a5-70e6-5e7b-bd1e-67eecfbc644c/trials/ac217a09-039e-529a-add5-2b82130c4f0d}{FP8 task}; in a \href{https://hub.harborframework.com/jobs/96ad98a5-70e6-5e7b-bd1e-67eecfbc644c/trials/c76e7165-023f-56cf-b0a5-3aec7003995b}{VBA application migration task}, it reports that all self-tests pass, but only 26/28 hidden workflows pass.}

\FloatBarrier

\subsection{Benchmark Validation}
\label{subsec:validation}

We validate the evaluation protocol through oracle evaluation of reference implementations, sensitivity to verifier choice, and agreement with human judgments. The first two assess the evaluation pipeline and the stability of relative model performance; human review directly measures whether correct scenarios are rejected or incorrect scenarios are accepted.

\subsubsection{Evaluation Validity}
\label{subsubsec:evaluation-validity}

\paragraph{Oracle evaluation.} We evaluate the reference software for each of the $37$ tasks as the candidate implementation, using the same execution procedure, hidden episodes, and scoring pipeline as in the main evaluation. Since each candidate is the reference implementation itself, it should ideally pass every episode; this experiment therefore measures score losses introduced by the evaluation pipeline on correct implementations. Under the equal task weighting in Section~\ref{subsec:protocol}, the overall oracle score is $98.4\%$. The category scores are $99.36\%$ for full-stack web, $97.75\%$ for browser front-end, $98.58\%$ for desktop document, $97.14\%$ for desktop media, and $99.17\%$ for terminal TUI. We inspect every failed episode and find that all failures arise from interaction errors made by the evaluator agent. The near-perfect scores across all five categories, with an overall loss of approximately $1.6$ percentage points, indicate that the evaluator introduces little interaction noise on correct software and that the pipeline reliably recognizes the functionality of the reference implementations.

\paragraph{Sensitivity to the agentic verifier.} The main evaluation uses Kimi K3 (\texttt{high}) as the agentic verifier. We select five solving configurations spanning different performance levels and model families: Claude Sonnet 5.5 (\texttt{max}), GPT-6.1 Sol (\texttt{max}), Claude Opus 5.5 (\texttt{low}), Kimi K3.1 Pro (\texttt{max}), and DeepSeek-V4.1-Flash-1017 (\texttt{max}). We re-evaluate the same candidate implementations using GPT-6.1 Sol (\texttt{high}), obtaining $185$ paired task scores across all $37$ tasks.

\begin{figure}[!htbp]
  \centering
  \includegraphics[width=\linewidth]{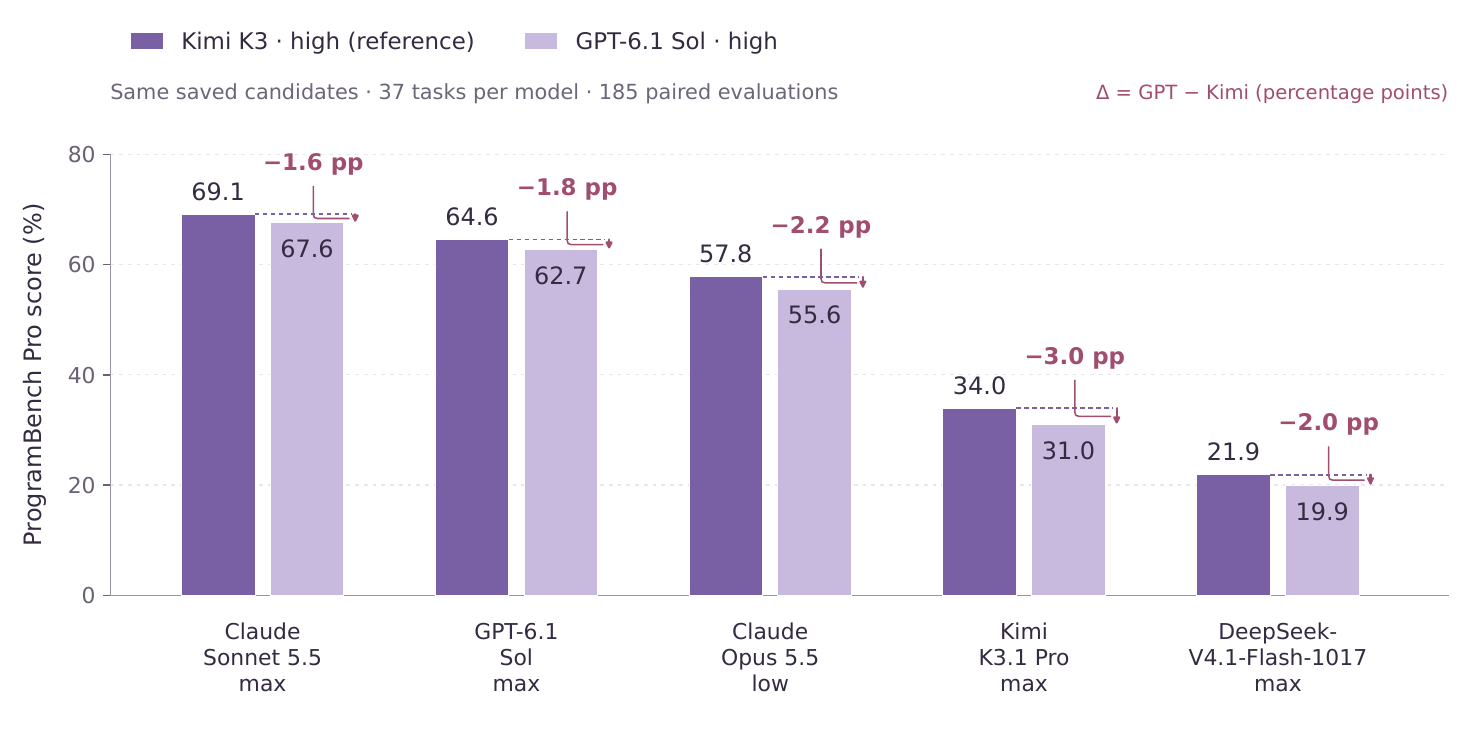}
  \caption{\textbf{Sensitivity to the agentic verifier.} The same saved candidates from five solving configurations are evaluated by Kimi K3 (\texttt{high}; reference) and GPT-6.1 Sol (\texttt{high}), giving $185$ paired task scores. Each bar is the mean episode pass rate across all $37$ tasks. Dashed lines indicate the Kimi reference scores; arrows and labels show GPT minus Kimi in percentage points.}
  \label{fig:agentic-verifier}
\end{figure}

As shown in Figure~\ref{fig:agentic-verifier}, GPT-6.1 Sol assigns slightly lower overall scores to all five configurations, with an average decrease of $2.1$ percentage points. The configuration-level mean scores are highly correlated (Pearson $r=0.9998$), and the ranking is unchanged. These results indicate that the relative performance of the configurations examined here is stable across the two verifiers. Agreement between automatic evaluators, however, does not directly establish whether their judgments are correct, motivating an independent human review.

\FloatBarrier

\subsubsection{Agreement with Human Judgments}
\label{subsubsec:human-validation}

\paragraph{Sampling and human review.} We randomly sample two episodes from each configuration--task pair across the five configurations and all $37$ tasks, covering $185$ candidate implementations and $370$ episode instances. We sample one episode from each of the Kimi pass and nonpass strata; when only one stratum is nonempty, we sample two episodes from that stratum without replacement. Two human reviewers independently assess each complete episode under the same acceptance criteria, examining the reference and candidate interaction records and frontend and backend artifacts while blinded to the model judgments and each other's assessments. Their agreement before adjudication is $98.92\%$, and a third reviewer adjudicates the four disagreements. The final human labels comprise $180$ passes and $190$ failures.

\paragraph{False rejections and false acceptances.} We define passing as the positive class. Taking the final human labels as the reference, a false negative (FN) occurs when an episode passes human review but fails automatic evaluation; a false positive (FP) occurs in the reverse case. Because each configuration--task pair is sampled by automatic pass/nonpass status, we restore stratum weights using inclusion probabilities, normalize within each pair by its number of eligible agentic episodes, and aggregate with equal weights over tasks and configurations. We use the resulting weighted agreement and error rates as the primary metrics. The denominators for the false negative rate (FNR), false positive rate (FPR), and error proportion among automatically accepted episodes are the weighted totals of human-approved, human-rejected, and automatically accepted episodes, respectively. As shown in Table~\ref{tab:human-verifier}, Kimi and GPT agree with the human judgments at rates of $92.80\%$ and $91.47\%$, respectively. Kimi's false negative and false positive rates are $3.73\%$ and $11.92\%$, compared with $10.07\%$ and $6.43\%$ for GPT. Among automatically accepted episodes, the proportions labeled incorrect by humans are $8.34\%$ and $4.99\%$, respectively. GPT accepts fewer scenarios that humans judge incorrect, but also rejects more scenarios that humans judge correct, indicating a comparatively conservative evaluation tendency.

\begin{table}[!htbp]
  \centering
  \caption{\textbf{Agreement between agentic verifiers and human judgments.} Both verifiers are compared against the same $370$ human labels, with sampling weights restored and tasks and configurations weighted equally.}
  \label{tab:human-verifier}
  \begingroup
  \small
  \setlength{\tabcolsep}{4pt}
  \renewcommand{\arraystretch}{1.18}
  \begin{tabular*}{\linewidth}{@{\extracolsep{\fill}}lcc@{}}
    \toprule
    Weighted metric & Kimi K3 (\texttt{high}) & GPT-6.1 Sol (\texttt{high}) \\
    \midrule
    Agreement (\%) & $92.80$ & $91.47$ \\
    False negative rate (\%) & $3.73$ & $10.07$ \\
    False positive rate (\%) & $11.92$ & $6.43$ \\
    Error among accepted episodes (\%) & $8.34$ & $4.99$ \\
    \addlinespace[2pt]
    Score bias (percentage points) & $+2.14$ & $-1.68$ \\
    \bottomrule
  \end{tabular*}
  \endgroup
  \par\vspace{4pt}
  \begin{minipage}{\linewidth}
    \fontsize{8}{9.7}\selectfont
    Agreement and error rates use inverse inclusion-probability weights, normalized by the number of eligible agentic episodes within each configuration--task pair. FNR, FPR, and the error rate among accepted episodes use weighted human passes, human failures, and automatic passes as their respective denominators. Score bias is normalized by the full episode count of each task; positive values indicate overestimation by the automatic evaluator.
  \end{minipage}
\end{table}

\Needspace{6\baselineskip}
\paragraph{Effect on scores.} To estimate the effect of evaluation errors on the reported scores, we restore the same sampling weights but normalize by each task's full episode count, then average equally over the $37$ tasks and five configurations. Defining bias as the automatic score minus the human score, the mean bias is $+2.14$ percentage points for Kimi and $-1.68$ for GPT. This direction is consistent with the lower scores assigned by GPT in the verifier comparison in Section~\ref{subsubsec:evaluation-validity}.

Both verifiers achieve weighted agreement above $90\%$ with independent human judgments, indicating that automatic evaluation reliably reflects whether candidate implementations satisfy scenario requirements. This human comparison provides direct support for the validity of our agentic evaluation protocol.
\FloatBarrier

\subsubsection{Case Studies}
\label{subsubsec:case-studies}

\begin{figure}[!htbp]
  \centering
  \includegraphics[width=\linewidth]{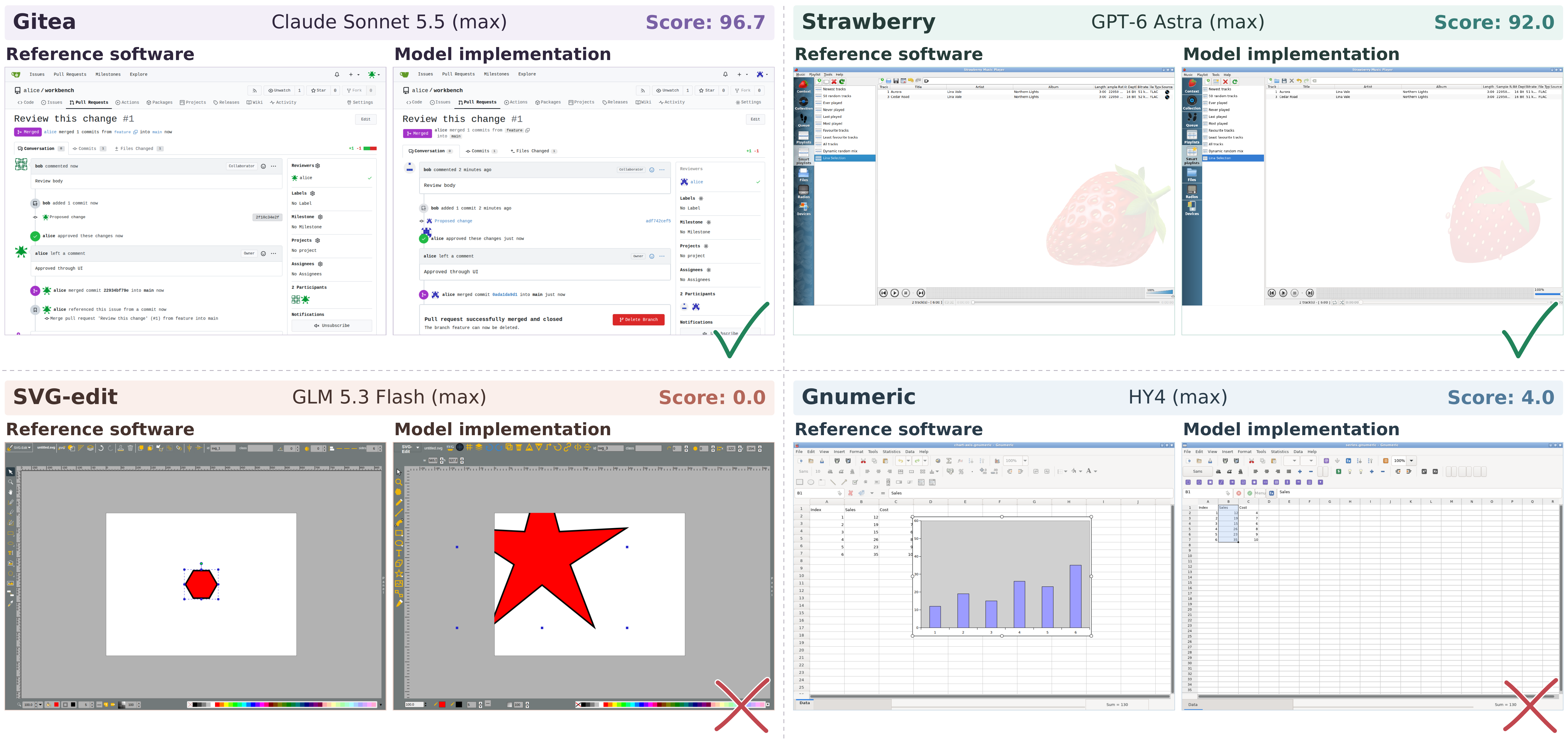}
  \caption{\textbf{Representative successes and failures across four application categories.} Each pair shows the reference software (left) and the model implementation (right) at the same evaluation checkpoint. Top left, Sonnet reproduces Gitea's pull-request approval and merge flow; top right, Astra reproduces a rule-based playlist in Strawberry. Bottom left, GLM draws a star instead of the requested hexagon in SVG-edit; bottom right, HY4 leaves the spreadsheet without the requested chart in Gnumeric. Header scores are task-level episode pass rates (\%). Green checks and red crosses indicate success or failure of the illustrated episode.}
  \label{fig:case-studies}
\end{figure}

Figure~\ref{fig:case-studies} illustrates successful and unsuccessful scenarios across four application categories, showing observable functional differences behind the scores. In Gitea, Sonnet correctly completes pull-request approval and merging; in Strawberry, GPT-6 Astra generates a playlist that satisfies the specified rules. In contrast, GLM draws a five-pointed star in SVG-edit instead of the required hexagon, while HY4 retains the spreadsheet interface in Gnumeric but fails to create the requested column chart. These cases illustrate that presenting an interface does not ensure functional completion. The quantitative agreement results in this section are based on the independent human annotations above, rather than extrapolated from a small set of illustrative cases.

\FloatBarrier

\section{Related Work}
\label{sec:related_work}

\paragraph{Software engineering benchmarks.}
Evaluation of coding agents has progressed from function-level synthesis~\citep{chen2021codex,hendrycks2021apps,jain2025livecodebench} to repository-level tasks. SWE-bench~\citep{jimenez2024swebench} established issue resolution with ``red-to-green'' tests as the prevailing paradigm, later extended to multiple languages, live task streams, test generation, visual software, and whole-repository migration~\citep{zan2025multiswebench,zhang2025swebenchlive,mundler2025swtbench,yang2024swebenchm,wang2024repotransbench,khatry2025crustbench,hong2026swerefactor}, alongside repair pipelines and training environments built on such repositories~\citep{xia2024agentless,yang2025swesmith}; another line builds repositories from predefined skeletons or requirement documents~\citep{zhao2025commit0,li2024devbench,ding2026nl2repobench}. These tasks stay within an existing architecture or prescribed module boundaries, and their fixed unit tests rarely cover end-to-end usage. ProgramBench Pro instead starts from an empty workspace and evaluates end-to-end episodes.

\paragraph{Black-box software reconstruction.}
Recent benchmarks evaluate building software from scratch by reconstructing a program from its behavior. Closest to ours are ProgramBench~\citep{yang2026programbench} and MirrorCode~\citep{adamczewski2026mirrorcode}, where agents probe a reference executable without source access and are graded on input--output consistency, but both cover only command-line programs. Web, front-end, browser-game, slide, and 3D-content generation benchmarks~\citep{lu2025webgenbench,zhu2025frontendbench,xu2025webbench,zhang2025artifactsbench,qiao2026joyfrontbench,bai2026gamedevarena,si2024design2code,ge2025autopresent,gu2025blendergym,wang2026pptbench,lin2026frontier3dbench} check the generated results with browser scripts or multimodal judges, yet start from textual specifications or visual references rather than a running application. A complementary line reconstructs executable environments for training and evaluating computer-use agents~\citep{wang2026trace2world,wang2026webharbor}. ProgramBench Pro extends black-box reconstruction to $37$ mature applications across five categories and jointly evaluates visible interactions and backend state, without disclosing feature lists or test cases.

\paragraph{Computer-use benchmarks and visual interaction.}
Computer-use benchmarks evaluate how well agents operate existing software, spanning desktop applications~\citep{xie2024osworld,bonatti2024windowsarena}, functional and visually grounded web tasks~\citep{zhou2023webarena,koh2024visualwebarena}, and enterprise workflows and mobile apps~\citep{drouin2024workarena,rawles2024androidworld}, with BrowserGym unifying their browser interfaces~\citep{lesellier2024browsergym}. ProgramBench Pro instead lets agents explore the reference application through interaction on their own and build their own implementation, and then checks whether its visible behavior and backend results match the reference.

\paragraph{Long-horizon coding agents.}
As agent harnesses such as SWE-agent~\citep{yang2024sweagent}, OpenHands~\citep{wang2025openhands}, Claude Code, and Codex improve, benchmarks have stretched task horizons from minutes to hours or days~\citep{kwa2025longtasks}, covering long-horizon feature development and repository evolution~\citep{deng2025swebenchpro,sweevo2025,sweci2026}, command-line tasks~\citep{terminalbench2026}, stack migration~\citep{hong2026swerefactor}, ultra-long engineering suites~\citep{chu2026frontierswe,desai2026swemarathon,chi2026frontiereng}, algorithm design and machine-learning R\&D~\citep{imajuku2025alebench,chan2024mlebench,wijk2024rebench,chi2026ai4aibench}, visual reasoning~\citep{wang2025enigmaeval,zhang2026longpuzzlebench,hong2026visualcipher}, embodied control~\citep{liang2022codeaspolicies,fu2026capx,lee2026flybycode,li2026embodiedevo}, and requirement recovery within a simulated organization~\citep{lei2026swecowork}. These settings still start from an existing repository or a specified assignment, whereas ProgramBench Pro gives agents eight hours and an empty workspace with unknown feature boundaries. Multi-agent systems organize such work through agent conversations, specialized roles, and workflow orchestration~\citep{wu2023autogen,qian2023chatdev,hong2023metagpt,zhang2024aflow,hu2024adas,jiang2026workflowarena}; our ablations examine how this collaboration affects coverage and correctness when the target behavior must be discovered through exploration.

\Needspace{18\baselineskip}
\section{Conclusion}

We introduce ProgramBench Pro to evaluate whether agents can independently build real-world software within eight hours by reconstructing 37 mature applications across five categories from black-box access. Episodes represent complete usage scenarios, combining a frontend agentic verifier with deterministic backend checks to assess end-to-end functionality. Among 11 evaluated models, the best configuration scores only 69.1, while 7 models remain below 35 at their best configurations, highlighting substantial gaps in complete software development.

Trajectory analysis and ablations reveal that models overlook complex behavioral variants, struggle with desktop software requiring visual interaction, and misjudge remaining time and completion. Multi-agent orchestration that combines parallel exploration, distributed implementation, and differential verification effectively expands behavioral coverage. We hope ProgramBench Pro will help advance agents toward reliable, independent development of complete software.

\par\FloatBarrier

\bibliographystyle{unsrtnat}
\begingroup
\renewcommand{\bibfont}{\fontsize{8.5}{10}\selectfont}
\setlength{\bibsep}{0pt plus 0.2pt}
\bibliography{ref}
\endgroup

\clearpage
\appendix

\section{Detailed Task Catalog}
\label{app:task_catalog}

Table~\ref{tab:benchmark-composition} summarizes project and evaluation statistics by category.

\begin{table}[!htbp]
  \centering
  \caption{\textbf{Benchmark composition by category.} Each statistic is an arithmetic mean over tasks; the overall row averages all $37$ tasks. Stars and code lines are reported in thousands (k).}
  \label{tab:benchmark-composition}
  \begingroup
  \small
  \setlength{\tabcolsep}{5pt}
  \renewcommand{\arraystretch}{1.15}
  \begin{tabular*}{\linewidth}{@{\extracolsep{\fill}}lrrrrrr@{}}
    \toprule
    & & \multicolumn{5}{c}{Mean per task} \\
    \cmidrule(l){3-7}
    Category & Tasks & \shortstack{GitHub\\stars (k)} & \shortstack{Code lines\\(k)} & Episodes & \shortstack{Frontend\\points} & \shortstack{Backend\\points} \\
    \midrule
    Full-stack web & $7$ & $19.2$ & $97.1$ & $63.3$ & $110.9$ & $1{,}703.4$ \\
    Browser front-end & $7$ & $22.0$ & $45.2$ & $95.3$ & $244.3$ & $1{,}378.3$ \\
    Desktop document & $8$ & $20.2$ & $142.2$ & $88.3$ & $154.6$ & $1{,}422.1$ \\
    Desktop media & $7$ & $9.9$ & $249.2$ & $62.0$ & $84.1$ & $1{,}539.4$ \\
    Terminal TUI & $8$ & $18.8$ & $31.5$ & $188.3$ & $119.4$ & $1{,}175.4$ \\
    \midrule
    {\bfseries Overall} & $37$ & $18.1$ & $111.6$ & $101.5$ & $142.4$ & $1{,}435.9$ \\
    \bottomrule
  \end{tabular*}
  \endgroup
  \par\vspace{4pt}
  \begin{minipage}{\linewidth}
    \fontsize{8}{9.7}\selectfont
    Code lines are nonblank, noncomment lines in the pinned upstream source releases, measured with \texttt{cloc} 2.06 after excluding vendored dependencies, test/documentation files, translations, and generated or data assets. GitHub stars were collected on 18 November 2026; Gnumeric uses its GitHub mirror. Frontend and backend points follow the frozen evaluation manifests (Section~\ref{subsec:protocol}).
  \end{minipage}
\end{table}

Table~\ref{tab:task-catalog} lists all $37$ ProgramBench Pro tasks, their application categories, and statistics on the upstream projects and evaluation sets. Each task uses a pinned release of the reference software; episode counts and frontend and backend point counts come from its frozen evaluation manifest. The benchmark contains $3{,}756$ episodes, $5{,}267$ frontend points, and $53{,}128$ backend points in total.

GitHub stars were collected on 18 November 2026. Code lines follow the same counting procedure as Table~\ref{tab:benchmark-composition}.

\begingroup
\fontsize{9}{10.5}\selectfont
\setlength{\tabcolsep}{3pt}
\renewcommand{\arraystretch}{1.02}
\setlength{\LTleft}{\fill}
\setlength{\LTright}{\fill}
\begin{longtable}{@{}llrrrrr@{}}
\caption{Per-task statistics for all ProgramBench Pro tasks. Software versions are the reference releases used in the benchmark; stars, code lines, and evaluation counts are raw integers.}\label{tab:task-catalog}\\
\toprule
Software (version) & Category & \shortstack{GitHub\\stars} & \shortstack{Code\\lines} & \shortstack{Test\\episodes} & \shortstack{Frontend\\points} & \shortstack{Backend\\points} \\
\midrule
\endfirsthead
\multicolumn{7}{l}{Table~\thetable\quad ProgramBench Pro task catalog (continued)}\\
\toprule
Software (version) & Category & \shortstack{GitHub\\stars} & \shortstack{Code\\lines} & \shortstack{Test\\episodes} & \shortstack{Frontend\\points} & \shortstack{Backend\\points} \\
\midrule
\endhead
\midrule\multicolumn{7}{r}{Continued on next page}\\
\endfoot
\bottomrule
\endlastfoot
Gitea 1.22.6 & Full-stack web & $59{,}148$ & $245{,}499$ & $61$ & $102$ & $3{,}275$ \\
Grocy 4.7.1 & Full-stack web & $9{,}691$ & $53{,}101$ & $52$ & $130$ & $1{,}817$ \\
Kanboard 1.2.56 & Full-stack web & $9{,}963$ & $48{,}783$ & $77$ & $124$ & $1{,}561$ \\
Komga 1.29.2 & Full-stack web & $6{,}859$ & $109{,}564$ & $67$ & $123$ & $1{,}866$ \\
Mealie 3.29.0 & Full-stack web & $13{,}932$ & $78{,}807$ & $61$ & $115$ & $1{,}352$ \\
Miniflux 2.3.4 & Full-stack web & $9{,}951$ & $41{,}574$ & $65$ & $97$ & $1{,}014$ \\
Navidrome 0.64.2 & Full-stack web & $24{,}828$ & $102{,}338$ & $60$ & $85$ & $1{,}039$ \\
\addlinespace[3pt]
BentoPDF 2.8.10 & Browser front-end & $16{,}390$ & $175{,}985$ & $94$ & $346$ & $1{,}354$ \\
drawDB 1.8.2 & Browser front-end & $40{,}336$ & $30{,}850$ & $79$ & $225$ & $1{,}174$ \\
IT-Tools 2024.10.22 & Browser front-end & $41{,}303$ & $15{,}072$ & $122$ & $139$ & $1{,}729$ \\
JSON Editor 10.4.3 & Browser front-end & $12{,}267$ & $12{,}701$ & $128$ & $275$ & $2{,}251$ \\
Piskel 0.15.0 & Browser front-end & $12{,}997$ & $26{,}702$ & $91$ & $216$ & $1{,}278$ \\
StackEdit 5.15.4 & Browser front-end & $23{,}102$ & $25{,}685$ & $102$ & $273$ & $1{,}260$ \\
SVG-edit 7.4.2 & Browser front-end & $7{,}903$ & $29{,}413$ & $51$ & $236$ & $602$ \\
\addlinespace[3pt]
CherryTree 1.7.2 & Desktop document & $4{,}002$ & $47{,}998$ & $109$ & $184$ & $1{,}095$ \\
Gnumeric 1.12.62 & Desktop document & $105$ & $349{,}496$ & $99$ & $193$ & $2{,}396$ \\
Joplin 3.7.21 & Desktop document & $57{,}227$ & $239{,}462$ & $70$ & $196$ & $1{,}583$ \\
MarkText 0.23.0 & Desktop document & $64{,}127$ & $95{,}890$ & $59$ & $30$ & $354$ \\
Money Manager Ex 1.9.4 & Desktop document & $2{,}293$ & $96{,}730$ & $93$ & $175$ & $1{,}882$ \\
Xournal++ 1.3.8 & Desktop document & $15{,}687$ & $78{,}894$ & $104$ & $198$ & $1{,}740$ \\
Zim 0.77.2 & Desktop document & $2{,}206$ & $44{,}421$ & $57$ & $123$ & $667$ \\
Zotero 10.0.6 & Desktop document & $15{,}977$ & $184{,}575$ & $115$ & $138$ & $1{,}660$ \\
\addlinespace[3pt]
Audacity 2.4.2 & Desktop media & $19{,}100$ & $226{,}177$ & $72$ & $70$ & $3{,}506$ \\
darktable 5.6.2 & Desktop media & $13{,}470$ & $406{,}913$ & $80$ & $103$ & $1{,}343$ \\
Hydrogen 1.2.7 & Desktop media & $1{,}356$ & $84{,}970$ & $52$ & $97$ & $1{,}021$ \\
LMMS 1.2.2 & Desktop media & $10{,}685$ & $112{,}317$ & $56$ & $84$ & $1{,}219$ \\
MuseScore Studio 4.7.6 & Desktop media & $15{,}437$ & $684{,}602$ & $51$ & $45$ & $807$ \\
MusicBrainz Picard 3.0.3 & Desktop media & $5{,}382$ & $86{,}748$ & $48$ & $92$ & $1{,}015$ \\
Strawberry 1.2.31 & Desktop media & $4{,}085$ & $142{,}733$ & $75$ & $98$ & $1{,}865$ \\
\addlinespace[3pt]
calcurse 4.8.2 & Terminal TUI & $1{,}321$ & $19{,}247$ & $123$ & $120$ & $1{,}206$ \\
cmus 2.13.0 & Terminal TUI & $6{,}296$ & $42{,}300$ & $192$ & $133$ & $1{,}410$ \\
lazygit 0.66.2 & Terminal TUI & $83{,}947$ & $68{,}132$ & $221$ & $111$ & $709$ \\
micro 2.0.15 & Terminal TUI & $29{,}914$ & $18{,}319$ & $225$ & $126$ & $1{,}295$ \\
Newsboat 2.45 & Terminal TUI & $3{,}945$ & $43{,}649$ & $161$ & $117$ & $1{,}227$ \\
taskwarrior-tui 0.27.0 & Terminal TUI & $2{,}159$ & $10{,}060$ & $141$ & $100$ & $1{,}184$ \\
Tig 2.6.1 & Terminal TUI & $13{,}385$ & $20{,}560$ & $272$ & $124$ & $1{,}064$ \\
VisiData 3.4 & Terminal TUI & $9{,}475$ & $29{,}968$ & $171$ & $124$ & $1{,}308$ \\
\midrule
{\bfseries Total (37 tasks)} & 5 categories & $670{,}251$ & $4{,}130{,}235$ & $3{,}756$ & $5{,}267$ & $53{,}128$ \\
\end{longtable}
\endgroup

\FloatBarrier

\clearpage
\section{Evaluation Settings}
\label{app:evaluation_settings}

\subsection{Instructions for the Solving Agent}
\label{app:solver_instruction}

Each task's \mbox{\texttt{instruction.md}} specifies the objective, rules, delivery requirements, and black-box interface. All tasks share a common instruction template, in which only a few fields, such as the runtime contract, vary across tasks.

\needspace{5\baselineskip}
\paragraph{Category-specific runtime contracts.}
Table~\ref{tab:instruction-variants} compares the runtime contract across categories. Full-stack web and browser front-end tasks share a browser runtime contract; desktop document and desktop media tasks share a native desktop contract; terminal TUI tasks run in a pseudo-terminal.

\begin{table}[H]
  \centering
  \caption{Main runtime contracts in the instructions for each category.}
  \label{tab:instruction-variants}
  \begingroup
  \small
  \renewcommand{\arraystretch}{1.2}
  \begin{tabularx}{\linewidth}{@{}p{0.18\linewidth}X@{}}
    \toprule
    Category & Runtime contract \\
    \midrule
    Full-stack web & Serve pages and HTTP interfaces on \mbox{\texttt{HOST}} and \mbox{\texttt{PORT}}, with persistent state under \mbox{\texttt{DATA\_DIR}}. \\
    Browser front-end & Run in Chromium, supporting page interactions, local storage, and file import/export. \\
    Desktop document & Expose native windows through X11 and AT-SPI, with document exchange, command-line tools, or local APIs. \\
    Desktop media & Expose media workspaces through X11 and AT-SPI, with audio, scripting, or conversion interfaces as required by the software. \\
    Terminal TUI & Run in a $120$-column, $36$-row pseudo-terminal, supporting keyboard input and native CLI or control interfaces. \\
    \bottomrule
  \end{tabularx}
  \endgroup
\end{table}

\FloatBarrier
\needspace{6\baselineskip}
\subsection{Runtime Environment and Rollout Configuration}
\label{app:rollout_configuration}

Table~\ref{tab:rollout-settings} summarizes the settings for the main experiments. For each model--effort configuration, we evaluate submissions on all 37 tasks against hidden tests. During development, the agent and reference software run in separate containers. At test time, the submission is copied into an independent verifier container, where the same black-box runtime launches the candidate application. The reference application's files and processes, along with hidden tests and frozen reference data, remain inaccessible to the solving agent.

\begin{table}[!htbp]
  \centering
  \caption{Runtime environment and evaluation settings for the main experiments. Resources are container quotas; model inference uses remote APIs.}
  \label{tab:rollout-settings}
  \begingroup
  \small
  \renewcommand{\arraystretch}{1.18}
  \begin{tabularx}{\linewidth}{@{}p{0.18\linewidth}X@{}}
    \toprule
    Item & Setting \\
    \midrule
    Harness & Harbor 0.24.0; development and hidden evaluation run in separate phases. \\
    Agent runner & Codex CLI 0.162.1 for GPT-family models; Claude Code CLI 2.1.296 for all other models. \\
    Models and runs & $11$ models and $21$ model--effort configurations, each evaluated on all $37$ tasks, yielding $777$ task-level evaluations. See Table~\ref{tab:main-results} for the configurations. \\
    Time limit & $8$ hours ($28{,}800$ seconds) per task, including exploration, implementation, and self-testing. \\
    Compute & $4$ vCPUs, $16$ GiB memory, and $20$ GiB storage per agent container; network access restricted to model APIs; preinstalled tools and libraries. \\
    Container isolation & Separate agent and reference containers during development; an independent verifier container for hidden evaluation. \\
    Frontend verifier & \mbox{\texttt{kimi-k3}} at \mbox{\texttt{high}} reasoning effort. \\
    Backend checks & Deterministic programs read results through public APIs, CLIs, the clipboard, or files, normalize them under task-specific rules, and compare them against frozen reference results. \\
    \bottomrule
  \end{tabularx}
  \endgroup
\end{table}

\clearpage
\section{Task and Episode Construction}
\label{app:task_construction}

This appendix describes how a real application becomes a reconstruction task as defined in Section~\ref{subsec:task_formulation}, and how its hidden episode set is built. Construction proceeds at two levels: we first fix the reference software, runtime environment, and interaction boundary, then turn concrete usage scenarios proposed by human experts in software engineering into reproducible episodes, with an agent extending behavioral coverage. For each task, we first construct $4$ episodes under the supervision of these experts throughout the process. These serve as examples for constructing the remaining scenarios, followed by human spot checks and a full evaluation of the original application for acceptance.

\subsection{From Upstream Software to a Reconstruction Task}
\label{app:construction_task}

We first select an official upstream release of the reference software $R$, prepare its dependencies, startup procedure, and initial state in an isolated container, and confirm that it runs independently offline. The black-box interface $O$ organizes basic operations around three interaction surfaces: browser, native desktop, and terminal. Full-stack web and browser front-end tasks use browser interactions; desktop document and desktop media tasks use native windows; terminal TUI tasks use a pseudo-terminal. Each task supplements these basic operations with API, CLI, and restricted file-exchange channels as supported by the application. Exploration, reference recording, and candidate evaluation for a given task all use this interface, keeping the operations and observations required by evaluation within the solving agent's accessible scope.

The environment also defines the scope of evaluation. Features that require external services or specific hardware are excluded from offline scenarios. Features of the reference software that can execute arbitrary commands or access arbitrary paths, such as plugin scripts and external program invocations, are disabled to prevent the agent from bypassing the black-box boundary. The task instruction $I$ is described in Appendix~\ref{app:solver_instruction}. Together, the reference software and interface provide an environment for exploration, the instruction template specifies the delivery contract, and the following process produces the hidden episode set $E$.

\subsection{Seed Episodes under Human Supervision}
\label{app:construction_seed}

We use a scenario for creating and editing a note in Joplin to illustrate how a seed episode develops from a scenario proposed by a human into an executable evaluation specification, followed by reference recording and human review.

\paragraph{Human scenario design and demonstration.} Humans first propose concrete scenarios based on the application's practical uses, specifying the initial conditions, inputs, intended operations, and outcomes of interest, and execute them on the reference software. In this scenario, the user creates a note with a specified body in a designated notebook, renames it while checking that the body is preserved, and finally replaces the body with multilingual text. The scenario description states the complete usage goal, while the demonstration supplies concrete behavior for the construction agent to work from.

\paragraph{Conversion into an executable specification.} Given the scenario description, demonstration, and black-box interface definition, the construction agent writes the episode's initial-state setup, input materials, operation goals, and checkpoints. Each episode starts from a fresh program instance and clean state, with frontend and backend checkpoints defined at each operation stage as needed. Each checkpoint corresponds to one specific acceptance criterion. The agent specifies reference execution steps separately from acceptance criteria: the former generate reference evidence, while the latter define the required functional outcomes and allow candidates to use equivalent interface routes. Backend checks retrieve results through public channels such as APIs, CLIs, the clipboard, or files, without depending on implementation internals.

The resulting \texttt{note-create} episode is shown in Table~\ref{tab:episode-construction-example}. It organizes creation, renaming, and body editing of the same note into three successive operation stages, with frontend and backend checkpoints at each stage checking visible outcomes and actual data, respectively.

\begin{table}[!htbp]
  \centering
  \caption{\textbf{From a usage scenario to an executable episode: creating and editing a note in Joplin.} The initial state is a fresh profile with the designated notebooks and sample data prepared. The episode comprises $3$ operation stages with $4$ frontend and $4$ backend checkpoints in total. Renaming depends on creation, and body editing depends on renaming.}
  \label{tab:episode-construction-example}
  \begingroup
  \small
  \setlength{\tabcolsep}{5pt}
  \renewcommand{\arraystretch}{1.22}
  \begin{tabularx}{\linewidth}{@{}>{\raggedright\arraybackslash}p{0.12\linewidth}*{3}{>{\raggedright\arraybackslash}X}@{}}
    \toprule
    Operation stage & Operation goal & Frontend checkpoints & Backend checkpoints \\
    \midrule
    Create & Create Morning journal in Workbench and enter the two specified paragraphs. & The note is listed and open; both paragraphs are visible. & The body matches the input, and the note belongs to the correct notebook. \\
    Rename & Change the title to Morning journal --- revised. & The updated title is displayed. & The original body remains unchanged. \\
    Edit body & Replace the body with two lines containing French characters, Chinese, and Japanese text. & Both lines of the updated body are visible. & The retrieved body exactly matches the new input. \\
    \bottomrule
  \end{tabularx}
  \endgroup
\end{table}

\Needspace{8\baselineskip}
\paragraph{Execution, revision, and reference recording.} The construction agent runs the proposed episode on the fixed reference release, using execution feedback to make implicit setup requirements explicit and correct unreliable operations or insufficient observation logic. Once the specification is stable, deterministic recording scripts execute the reference software through $O$, saving screens before and after each operation stage together with backend observations to produce frozen reference data. This recording process makes no model calls.

\paragraph{Human review of seed episodes.} Humans review these outputs to check that the initial state is reproducible, the operation goals remain faithful to the original scenario, the reference evidence supports the acceptance criteria, and the checks neither omit required behavior nor impose excessive constraints. Specifications with issues are revised and recorded again. This complete process produces $4$ seed episodes per task, which serve as examples for subsequent construction.

\subsection{Expanding Seeds into the Full Episode Set}
\label{app:construction_expansion}

Using the reviewed seed episodes as examples, the construction agent surveys the application's functionality within the evaluation boundary, organizes further scenarios by function, and extends coverage to relevant input conditions, state changes, and error paths. The examples establish how initial states, operation goals, reference execution, and acceptance criteria are organized. Humans then spot-check the resulting episodes, returning identified issues to the corresponding construction step for revision. Human scenarios and final episodes need not have a one-to-one correspondence. A scenario may yield multiple episodes when it involves distinct usage goals or initial conditions that warrant separate evaluation. Multiple inputs for the same functionality may also be grouped within one episode, with corresponding checkpoints for each input. This organization supports both successive operations on the same object and systematic checks of related behavioral variants.

\subsection{Acceptance through Full Evaluation of the Reference Software}
\label{app:construction_acceptance}

After all episodes have been constructed, we submit the original software itself as the candidate and run the complete evaluation procedure against the frozen reference data. Kimi K3 (\texttt{high}) serves as the agentic verifier, operating the software and judging frontend checkpoints, while the same deterministic scripts perform backend checks. This step tests whether the scenarios are executable, whether the reference evidence and comparison rules are consistent, and whether the evaluator agent can complete the required operations on functionally correct software.

We inspect every failed episode. A task is accepted only if its episode pass rate is strictly greater than $95\%$ and human review confirms that all failures arise from operational mistakes by the evaluator agent. Tasks with issues in their initial states, reference data, or acceptance criteria are revised; affected reference data are recorded again before another full evaluation. Benchmark-wide oracle evaluation results are reported in Section~\ref{subsubsec:evaluation-validity}.

\end{document}